\pdfoutput=1
\documentclass[pdflatex,sn-nature]{sn-jnl}

\usepackage{graphicx}%
\usepackage{multirow}%
\usepackage{amsmath,amssymb,amsfonts}%
\usepackage{mathrsfs}%
\usepackage[title]{appendix}%
\usepackage{xcolor}%
\usepackage{textcomp}%
\usepackage{manyfoot}%
\usepackage{booktabs}%

\def\Ha{\ensuremath{\mathrm{H}\alpha}}
\def\Hb{\ensuremath{\mathrm{H}\beta}}
\def\HeI{He\,{\sc i}}
\def\MgII{Mg\,{\sc ii}}
\def\FeII{Fe\,{\sc ii}}

\def\OIII{[O\,{\sc iii}]}
\def\CaII{Ca\,{\sc ii}}
\def\SiII{Si\,{\sc ii}}
\def\TiII{Ti\,{\sc ii}}

\newcommand{\afyl}{SN~2026afyl}

\unnumbered

\begin{document}

\title{A standard candle two billion years after the Big Bang}

\author*[1]{\fnm{Ming-Yang} \sur{Zhuang}}\email{mingyang@illinois.edu}
\author[2]{\fnm{Lei} \sur{Hu}}
\author[1,3]{\fnm{Yue} \sur{Shen}}
\author[1]{\fnm{Zhiwei} \sur{Pan}}
\author[4,5]{\fnm{Justin D. R.} \sur{Pierel}}
\author[6]{\fnm{Lifan} \sur{Wang}}
\author[4]{\fnm{Michael} \sur{Engesser}}
\author[4]{\fnm{Matthew} \sur{Siebert}}
\author[1]{\fnm{Zachary} \sur{Stone}}
\author[7]{\fnm{Feige} \sur{Wang}}
\author[1]{\fnm{Qiaoya} \sur{Wu}}

\affil*[1]{\orgdiv{Department of Astronomy}, \orgname{University of Illinois Urbana-Champaign}, \orgaddress{\city{Urbana}, \postcode{61801}, \state{IL}, \country{USA}}}
\affil[2]{\orgdiv{Department of Physics and Astronomy}, \orgname{University of Pennsylvania}, \orgaddress{\city{Philadelphia}, \postcode{19104}, \state{PA}, \country{USA}}}
\affil[3]{\orgdiv{National Center for Supercomputing Applications}, \orgname{University of Illinois Urbana-Champaign}, \orgaddress{\city{Urbana}, \postcode{61801}, \state{IL}, \country{USA}}}
\affil[4]{\orgname{Space Telescope Science Institute}, \orgaddress{\city{Baltimore}, \postcode{21218}, \state{MD}, \country{USA}}}
\affil[5]{\orgdiv{Physics and Astronomy Department}, \orgname{Johns Hopkins University}, \orgaddress{\city{Baltimore}, \postcode{21218}, \state{MD}, \country{USA}}}
\affil[6]{\orgdiv{George P. and Cynthia Woods Mitchell Institute for Fundamental Physics and Astronomy, Department of Physics and Astronomy}, \orgname{Texas A\&M University}, \orgaddress{\city{College Station}, \postcode{77843}, \state{TX}, \country{USA}}}
\affil[7]{\orgdiv{Department of Astronomy}, \orgname{University of Michigan}, \orgaddress{\city{Ann Arbor}, \postcode{48109}, \state{MI}, \country{USA}}}

\abstract{Type~Ia supernovae serve as standardizable candles through an empirical relation between peak luminosity, light-curve width and color calibrated in the nearby Universe. Whether this relation holds in the younger, more metal-poor stellar populations of the early Universe remains uncertain. Here we report \afyl, an unlensed Type~Ia supernova at redshift $z=3.057$ discovered with the James Webb Space Telescope. Its projected separation of $2.1$~kiloparsecs from the center of the compact, metal-poor host galaxy allowed us to obtain a rest-frame optical spectrum with little host contamination. The spectrum shows the silicon and calcium absorption features of a normal Type~Ia supernova. A joint fit to the spectrum and three epochs of imaging places both its light-curve width and color within the ranges commonly used for cosmology. Applying the local luminosity calibration yields a distance modulus that differs from the prediction of a spatially flat $\Lambda$ cold dark matter cosmology by $-0.01\pm0.18$~magnitudes. This agreement suggests that the luminosity relation used to standardize nearby Type~Ia supernovae already held two billion years after the Big Bang.}

\maketitle

Type~Ia supernovae (SNe~Ia) revealed the accelerating expansion of the Universe \cite{Riess1998,Perlmutter1999} and remain central to constraints on dark energy \cite{Brout2022,DES2024}. Although these thermonuclear explosions of white dwarfs \cite{Maoz2014} vary in peak luminosity, empirical corrections for light-curve width and color standardize them as precise distance indicators \cite{Phillips1993,Tripp1998}. Yet as host stellar populations evolve over cosmic time, any residual dependence of standardized luminosity on progenitor age or metallicity could mimic changes in the expansion history \cite{Lentz2000,Timmes2003,RiessLivio2006}.

At redshift three the Universe was only about two billion years old, and no progenitor could be older. SNe~Ia at this epoch therefore test directly whether the local luminosity calibration holds in young stellar populations \cite{RiessLivio2006,Pierel2026}. Earlier space-based searches with the Hubble Space Telescope extended the SN~Ia Hubble diagram to $z\simeq2.3$ \cite{Riess2018}. The James Webb Space Telescope (JWST) has since confirmed two normal SNe~Ia through rest-frame optical spectra and light curves: SN~2025ogs at $z=2.05$ and SN~2023aeax at $z=2.15$ \cite{Siebert2026,Pierel2025}. By contrast, the only previous SN~Ia near $z\simeq3$, SN~2023adsy at $z=2.903$, exhibited an unusually red fitted color (color parameter $c\simeq0.9$), well outside the range used in cosmological analyses \cite{Pierel2024}, although substantial host-galaxy extinction could explain its red color \cite{Vinko2025}. Here we test this local luminosity calibration at $z>3$ with \afyl, the most distant spectroscopically confirmed SN~Ia to date, whose light-curve width and color both fall within standard cosmological selection cuts.

\subsection*{Discovery and host environment}

\begin{figure}[!htbp]
\centering
\includegraphics[width=\textwidth]{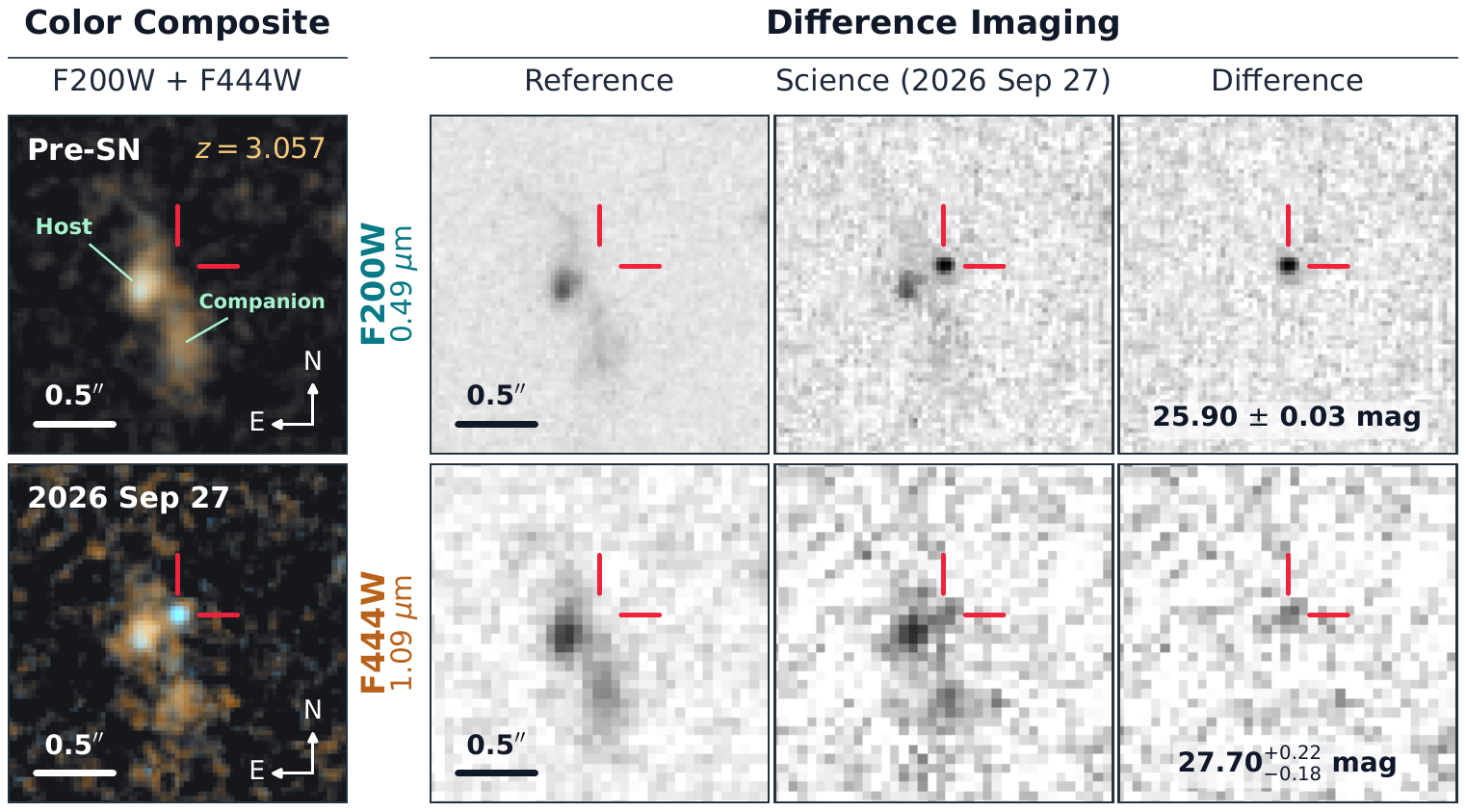}
\caption{\textbf{Discovery of \afyl.} The left panels show color composites (F200W in blue, F444W in gold) before the explosion (top, with the host and its southern companion labeled) and near maximum light on 27~September 2026 (bottom). The right panels show the pre-explosion reference, the 27~September science image and their difference in F200W (top; $0.49\,\mu\mathrm{m}$ rest frame) and F444W (bottom; $1.09\,\mu\mathrm{m}$ rest frame). The magnitudes in the difference images are from PSF photometry and have $1\sigma$ uncertainties. Red ticks mark the supernova, which lies $0.275''$ ($2.1$~kpc) west-northwest of the host. The scale bars are $0.5''$ (3.8~kpc) long. North is up and east is left.}\label{fig:disc}
\end{figure}

We discovered \afyl\ on 27~September 2026 in the Deep tier of the North Ecliptic Pole EXtragalactic Unified Survey (NEXUS), which observes the same field with JWST roughly every two months \cite{Shen2024,Zhuang2026EDR,Zhuang2026a}. Near maximum light the source had $\mathrm{F200W}=25.90\pm0.03$~mag and $\mathrm{F444W}=27.70^{+0.22}_{-0.18}$~mag in our NIRCam difference images (Fig.~\ref{fig:disc}). Retrospective F200W photometry of the 7~August image revealed the rising supernova, which brightened by 2.60~mag by 27~September and faded by 0.57~mag by 26~November. We obtained a NIRSpec PRISM spectrum 2.6~h after the last imaging visit (Fig.~\ref{fig:spec_lc}a and Extended Data Table~\ref{tab:obs}).

A separate NIRSpec observation of the host in August fixes the redshift at $z=3.057\pm0.003$ from prominent nebular emission lines (Extended Data Fig.~\ref{fig:ed_host_prism}). At this redshift, the three imaging epochs span 27.4~days in the supernova rest frame. The host is compact, with an effective radius of $0.073''$ ($\sim550$~pc), and forms a close pair with a redder, more extended southern companion that emits \OIII\ and \Ha\ at $z=3.06\pm0.01$ (Extended Data Fig.~\ref{fig:ed_class}a, b). \afyl\ lies $0.275''$ west-northwest of the host ($2.1$~kpc in projection, or 3.8 host effective radii), placing the bright host outside the NIRSpec shutter centered on the supernova.

\subsection*{A normal Type~Ia supernova at $z=3.057$}

The spectrum shows the characteristic \SiII~$\lambda6355$ and $\lambda5972$ absorption features of a normal SN~Ia after maximum light, together with strong \CaII\ H\&K and blends of \MgII\ and \FeII\ (Fig.~\ref{fig:spec_lc}b). A Gaussian fit to the \SiII~$\lambda6355$ absorption trough places the minimum at $\lambda_{\rm obs}=2.482^{+0.006}_{-0.004}\,\mu\mathrm{m}$ ($\lambda_{\rm rest}=6{,}118^{+14}_{-9}\,\text{\AA}$), corresponding to an expansion velocity of $11{,}400^{+500}_{-700}\,\mathrm{km\,s^{-1}}$. Estimates from two independent methods show that host light contributes little to this spectrum: forward-modeling the host contribution in the two-dimensional spectrum from the pre-explosion F200W image gives $\sim3\%$ of the extracted F200W flux, and fitting the extracted spectrum with supernova and galaxy templates gives $\sim4\%$ (Extended Data Fig.~\ref{fig:ed_class}d).

At the host redshift, all 35 leading matches to the continuum-subtracted spectrum in \texttt{SNID} \cite{Blondin2007} are SNe~Ia, 31 of them normal SNe~Ia. The closest match is SN~1999ef at 9.6~days past $B$-band maximum (Extended Data Fig.~\ref{fig:ed_class}c). Allowing a small offset around the host redshift, the best \texttt{SNID} match gives $z=3.064\pm0.026$, consistent with the nebular redshift. Fitting the full spectrum with \texttt{NGSF} \cite{Howell2005,Goldwasser2022} selects SN~2011fe at 11.4~days past maximum, with or without a host component. Both matches place the spectrum on the declining branch of the light curve, in agreement with the photometry.

Core-collapse templates are strongly disfavored by the spectrum and light-curve timing. Without a phase prior, the closest Type~Ic match in \texttt{NGSF}, SN~2007gr, places the November spectrum 6.4~days before maximum, whereas the supernova was already brighter 14.7 rest-frame days earlier. Post-maximum Type~Ib templates predict prominent optical \HeI\ absorption while lacking the deep \SiII~$\lambda6355$ trough \cite{Filippenko1997}. Joint fits to the light curve and spectrum likewise strongly disfavor all ten core-collapse templates tested (Methods). The relative strengths of \SiII\ and \CaII, together with weak \TiII\ absorption, further favor a normal SN~Ia over peculiar thermonuclear subtypes \cite{Taubenberger2017}.

\subsection*{A standardized distance from the light curve and spectrum}

\begin{figure}[!htbp]
\centering
\includegraphics[width=0.94\textwidth]{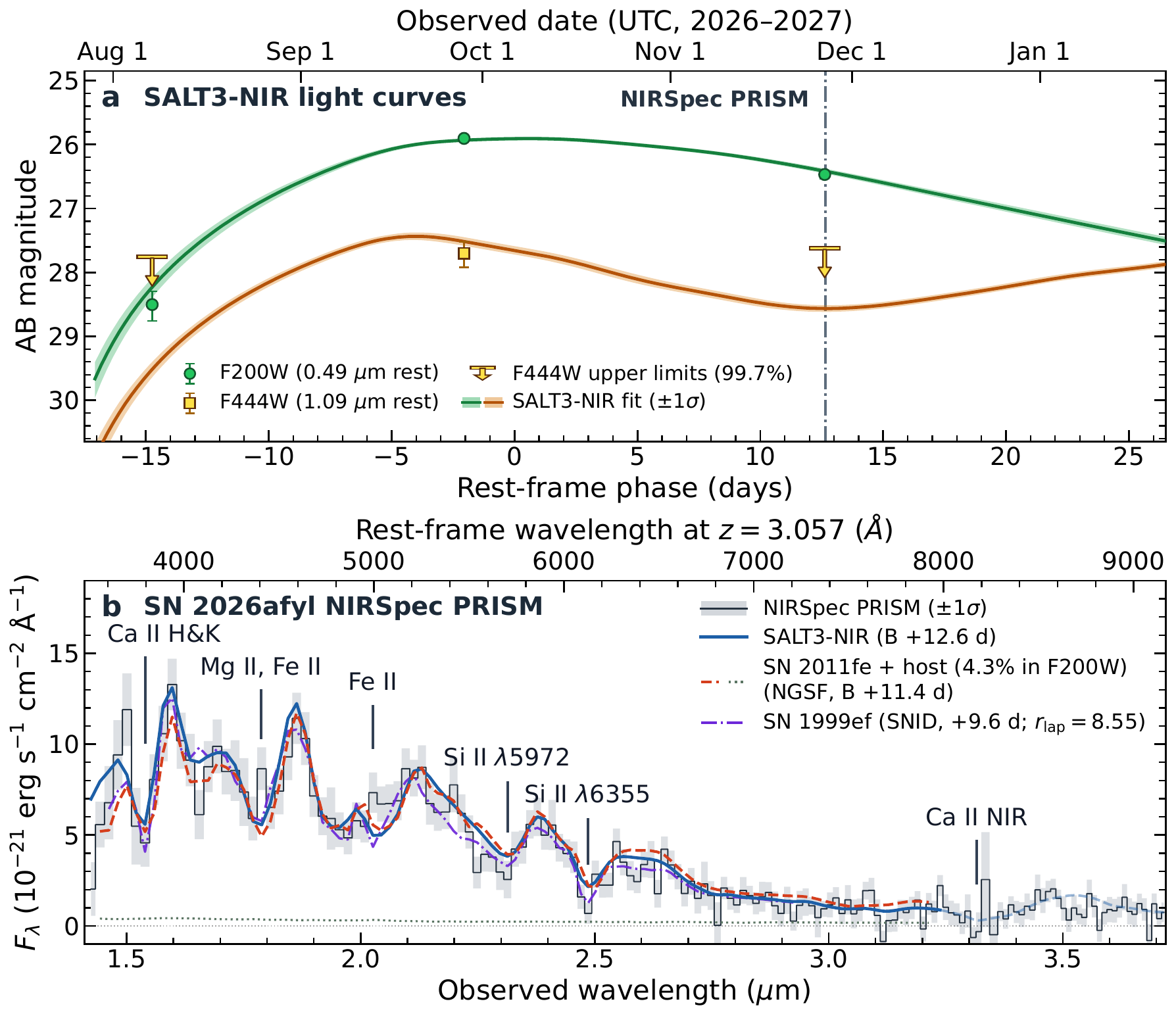}
\caption{\textbf{Light curves and spectrum of \afyl.} \textbf{a}, F200W ($0.49\,\mu\mathrm{m}$ rest frame; green circles) and F444W ($1.09\,\mu\mathrm{m}$ rest frame; yellow square) photometry. Error bars are $1\sigma$ and arrows are 99.7th-percentile upper limits in F444W. Curves and shading show the median and $1\sigma$ range of the joint \texttt{SALT3-NIR} fit in F200W (green) and F444W (orange-brown). The vertical line marks the NIRSpec PRISM observation. \textbf{b}, PRISM spectrum of 26~November 2026 (black, with $1\sigma$ uncertainties in gray), scaled to the F200W photometry from the same day. The blue curve shows the joint \texttt{SALT3-NIR} fit at $+12.6$~d, drawn solid over the fitted rest-frame range ($3{,}510$--$7{,}981\,\text{\AA}$) and dashed at longer wavelengths. The dashed red curve shows the best \texttt{NGSF} match, SN~2011fe at $+11.4$~d plus a host component that provides 4.3\% of the F200W flux and is also shown separately (dotted gray-green). The dash-dotted purple curve shows the best \texttt{SNID} match, SN~1999ef at $+9.6$~d, with its continuum adjusted for display. Labeled ticks mark absorption features characteristic of SNe~Ia. Phases are in rest-frame days from $B$-band maximum.}\label{fig:spec_lc}
\end{figure}

Only one of the three NIRCam visits detected \afyl\ in both filters. The photometry alone therefore allows a range of combinations of light-curve width and color. The November spectrum provides a further constraint on both quantities through its continuum shape and the phase dependence of its absorption features. We fitted the light curves and spectrum jointly with \texttt{SALT3-NIR} \cite{Pierel2022}, fixing the redshift to that of the host. An overall scaling factor for the spectrum was left free so that the imaging alone sets the flux scale, although the extracted spectrum already agrees with the contemporaneous F200W photometry to within a few percent (Fig.~\ref{fig:spec_lc} and Methods).

With photometry alone, the \texttt{SALT3-NIR} fit places about a quarter of the posterior probability at $c<-0.3$, outside the $|c|<0.3$ range commonly used for cosmology \cite{Brout2022,DES2024}. When the spectrum is included, the fit prefers a broader light curve and a less blue color, with $x_1=+0.33^{+0.34}_{-0.33}$ and $c=-0.173^{+0.030}_{-0.031}$. We find that only about 2\% of the supernovae in the Pantheon+ sample \cite{Brout2022,Scolnic2022} have bluer fitted colors. The joint fit also places the spectrum $12.65^{+0.29}_{-0.30}$ rest-frame days after $B$-band maximum.

The change in peak magnitude largely offsets the net change in the width and color corrections, so adding the spectrum shifts the median distance modulus by only $-0.03$~mag (from $47.07^{+0.18}_{-0.21}$ to $47.04\pm0.07$~mag, statistical only; Extended Data Fig.~\ref{fig:ed_salt_corner}). Including intrinsic scatter, weak gravitational lensing and uncertainty in the host-mass correction \cite{Tripp1998,Brout2022,Pierel2024}, we obtain $\mu=47.04\pm0.18$~mag on the $H_0=70\,\mathrm{km\,s^{-1}\,Mpc^{-1}}$ scale. We also fitted the same data with a second model, \texttt{BayeSN} W22x \cite{Mandel2022,Ward2023,Pierel2024H0pe}. With the spectrum included, its inferred distance modulus agrees with the \texttt{SALT3-NIR} value to within $0.05$~mag (compared with a $0.30$~mag difference from photometry alone; Methods, Extended Data Fig.~\ref{fig:ed_bayesn} and Extended Data Table~\ref{tab:fits}).

\subsection*{Progenitors in the early Universe}

The host is a small, metal-poor galaxy. Its nebular lines give an oxygen abundance of $12+\log(\mathrm{O/H})=8.01^{+0.12}_{-0.14}$, about one-fifth of the solar value \cite{Sanders2024}. Fits to its spectrum and six-band photometry give a stellar mass of $\log(M_\star/M_\odot)=7.82^{+0.14}_{-0.06}$ for our fiducial non-parametric bursty-continuity star-formation history (Extended Data Table~\ref{tab:host_sed}), and medians of $6.5\times10^7$ to $1.2\times10^8\,M_\odot$ across four histories (Extended Data Fig.~\ref{fig:ed_host_sed}). The stars suffer little dust attenuation ($A_V\simeq0.05$--$0.06$~mag), and the star-formation rate averaged over the past 10~Myr is about $1.5\,M_\odot\,\mathrm{yr}^{-1}$.

The age of the Universe at the explosion, 2.02~Gyr in our reference cosmology, is an upper limit on the delay between the formation of the progenitor system and the supernova. The stars in the host are much younger, with mass-weighted ages of 40 to 300~Myr. For a $t^{-1}$ delay-time distribution with a minimum delay of 40~Myr \cite{Maoz2014}, the probability of a delay shorter than 500~Myr is 89--100\% for the four histories, and 79--93\% when the more massive southern companion is included (Extended Data Fig.~\ref{fig:ed_host_sed}c and Methods). These estimates assume that the host as a whole represents the stars at the explosion site, which lies 3.8 effective radii from the host center.

At $z\simeq2.9$, SN~2023adsy also occurred in a low-mass, low-metallicity host, as inferred from broadband photometry \cite{Pierel2024}. The relative contributions of dust and intrinsic spectral diversity to its red color remain uncertain \cite{Vinko2025}. The blue color and normal spectrum of \afyl\ show that the extreme red color of SN~2023adsy is not universal in low-mass, metal-poor galaxies at this epoch. Such galaxies can also host SNe~Ia within the low-redshift color range.

\subsection*{Cosmological implications}

\begin{figure}[!htbp]
\centering
\includegraphics[width=0.96\textwidth]{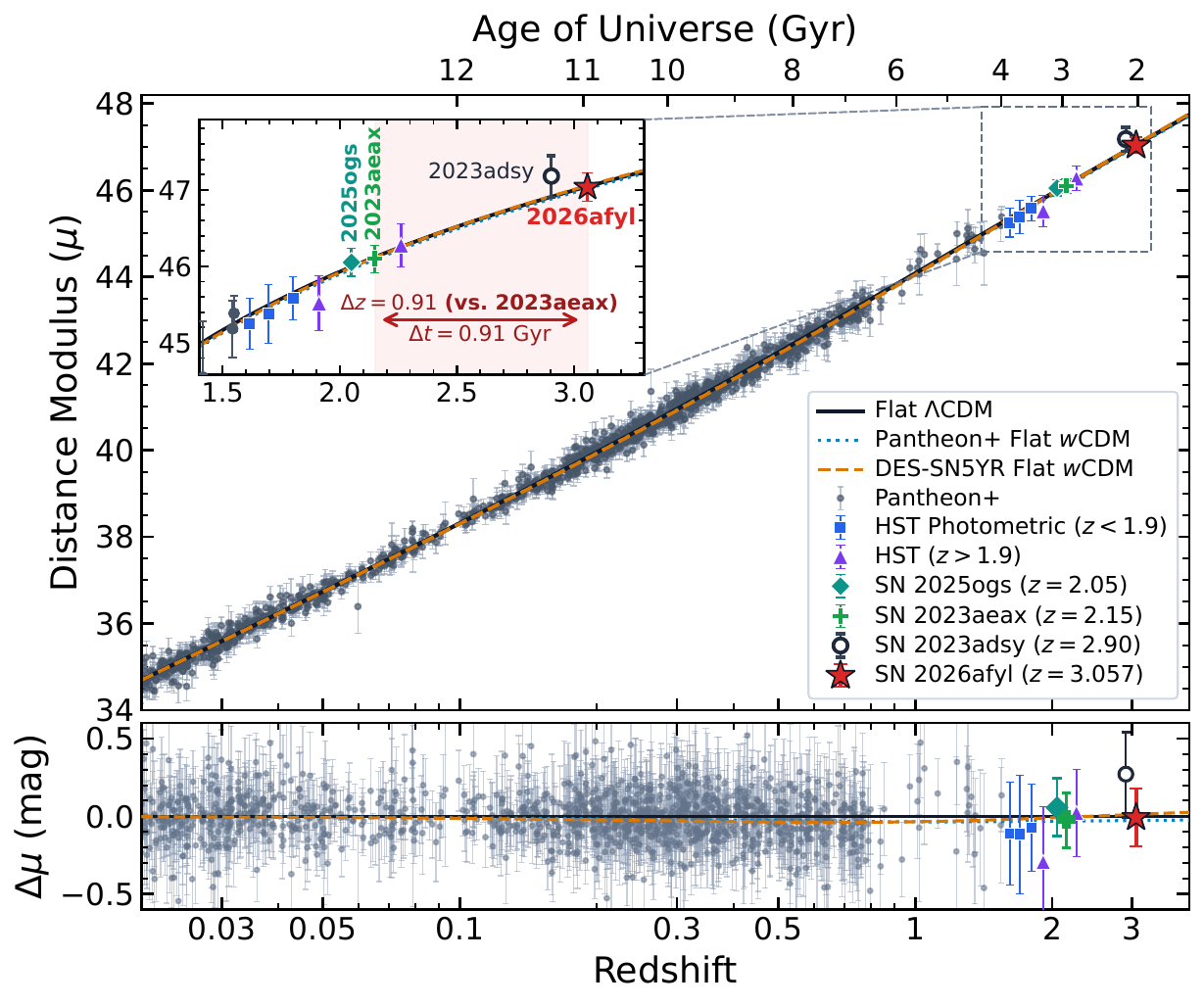}
\caption{\textbf{SN~Ia distances to $z=3.057$.} The top panel shows distance moduli for $H_0=70\,\mathrm{km\,s^{-1}\,Mpc^{-1}}$. Gray circles show Pantheon+ SNe~Ia \cite{Brout2022}, blue squares show photometrically classified Hubble Space Telescope (HST) SNe~Ia at $1.5<z<1.9$, and purple triangles show SN~Wilson and SN~Colfax, the two HST SNe~Ia at $z>1.9$. The other symbols show SN~2025ogs (teal diamond) \cite{Siebert2026}, SN~2023aeax (green cross) \cite{Pierel2025}, SN~2023adsy (open circle) \cite{Pierel2024} and \afyl\ (red star). The black curve and the upper age axis assume flat $\Lambda$CDM with $\Omega_{\rm m}=0.315$. Dotted blue and dashed orange curves show the flat $w$CDM fits to Pantheon+ \cite{Brout2022} and to the Dark Energy Survey five-year sample (DES-SN5YR) \cite{DES2024}, respectively. The inset enlarges the high-redshift end of the diagram, where the arrow spans the redshift interval between SN~2023aeax and \afyl, equivalent to $0.91$~Gyr of cosmic time. The bottom panel shows the observed minus predicted distance moduli for the reference $\Lambda$CDM model. Error bars are total $1\sigma$ uncertainties, which for \afyl\ include intrinsic scatter, weak lensing and the host-mass uncertainty.}\label{fig:hubble}
\end{figure}

\afyl\ exploded 0.91~Gyr earlier than SN~2023aeax at $z=2.15$ \cite{Pierel2025}. Unlike SN~2023adsy at $z=2.903$ \cite{Pierel2024,Vinko2025}, it can be standardized without extrapolating the \texttt{SALT3-NIR} color correction (Fig.~\ref{fig:hubble}). For a spatially flat $\Lambda$CDM model with a present-day matter density parameter $\Omega_{\rm m}=0.315$, the predicted distance modulus is 47.04~mag. The Hubble residual, defined as the observed minus predicted distance modulus, is $-0.01\pm0.18$~mag. It changes to $+0.02$ and $-0.02$~mag for the flat $w$CDM fits to Pantheon+ and DES-SN5YR, respectively \cite{Brout2022,DES2024}. Some studies find that blue, nearly dust-free SNe~Ia follow the same linear color relation, while others argue that they follow a shallower intrinsic color slope, which would shift the inferred distance modulus by $-0.11$~mag (Methods). This shift exceeds the $0.04$~mag spread among these three expansion histories but remains within the single-event uncertainty.

If we fix the expansion history to our reference cosmology, the 95\% confidence interval on any shift in the standardized absolute magnitude of \afyl\ relative to the local calibration is $-0.37$ to $+0.35$~mag. Weak lensing contributes 57\% of the variance. If we instead assume no evolution in standardized luminosity, \afyl\ alone gives $\Omega_{\rm m}=0.32^{+0.10}_{-0.08}$ for flat $\Lambda$CDM at fixed $H_0$ (68\% confidence, Methods). One supernova cannot constrain both.

Testing for luminosity evolution requires larger samples of well-characterized SNe~Ia spanning a range of redshifts, together with independent constraints on the expansion history. By demonstrating that a normal SN~Ia at $z>3$ is consistent with the local standardization relation from the rest-frame optical to the near-infrared, \afyl\ provides a high-redshift benchmark and calibration guidance for the upcoming Nancy Grace Roman Space Telescope High-Latitude Time-Domain Survey, whose reddest planned imaging filter in the \href{https://roman-docs.stsci.edu/roman-community-defined-surveys/high-latitude-time-domain-survey}{Deep Tier} (F184, $\lesssim2.0\,\mu\mathrm{m}$ \cite{Hounsell2018,Pierel2026}) samples only the rest-frame blue optical at $z\simeq3$. Combining repeated JWST imaging and spectroscopy, as in NEXUS \cite{Shen2024,Zhuang2026a}, with longer-wavelength JWST follow-up of Roman discoveries will allow direct tests of color-dependent evolution and build the high-redshift sample needed to separate progenitor evolution from dark energy.

\clearpage
\section{Methods}\label{sec:methods}

\subsection{Cosmology and conventions}

We adopt a spatially flat $\Lambda$CDM cosmology with $H_0=70\,\mathrm{km\,s^{-1}\,Mpc^{-1}}$ and $\Omega_{\rm m}=0.315$, as in recent JWST studies of SNe~Ia at $z>2$ \cite{Pierel2024,Pierel2025,Siebert2026}. At $z=3.057$ this gives a distance modulus of 47.044~mag, a cosmic age of 2.02~Gyr and a scale of 7.55~kpc per arcsecond. Magnitudes are in the AB system, phases are in rest-frame days from $B$-band maximum, and fitted quantities are posterior medians with 16th to 84th percentile intervals. Unless stated otherwise, photometry and spectra are corrected for Galactic extinction with $E(B-V)=0.031$~mag and $R_V=3.1$ \cite{Schlafly2011,Cardelli1989}.

\subsection{NIRCam imaging and discovery}

NEXUS images its Deep tier in F200W and F444W about every 60~days, with two dithered 311-s exposures per epoch (Ep) \cite{Shen2024,Zhuang2026EDR,Zhuang2026a}. Both exposures cover \afyl\ on 7~August (Ep08) and 27~September 2026 (Ep09), but only one does on 26~November (Ep10). We reduced the images with the \texttt{jwst} pipeline \cite{Bushouse2024}, following the procedures described in refs.~\citenum{Zhuang2026EDR,Zhuang2026a} for detector artifacts and sky background, registered the mosaics to Gaia DR3 and resampled them to 30~mas (F200W) and 60~mas (F444W) per pixel.

To search for transients, we matched the point-spread functions (PSFs) of each Deep epoch and the first epoch of the overlapping Wide tier (Wide Ep01) by cross-convolution, subtracted the images and decorrelated the noise \cite{Hu2024,Zhuang2026a}. We detected sources with \textsc{SExtractor} \cite{Bertin1996} and inspected the individual exposures to reject artifacts. Injected point sources are recovered with 50\% completeness at 28.15~mag in F200W and 27.29~mag in F444W \cite{Zhuang2026a}. We discovered \afyl\ in the Ep09 images at $(\alpha,\delta)=(268.526127^\circ,+65.185387^\circ)$ (J2000) and reported it to the Transient Name Server as AT~2026afyl.

\subsection{Difference imaging and PSF photometry}

For photometry we built deeper pre-explosion reference images by stacking six epochs in F200W (Wide Ep01 and Ep02, and Deep Ep02, Ep03, Ep05 and Ep06) and five in F444W (the same epochs except Wide Ep02) with inverse-variance weights. We excluded epochs with only one exposure at the supernova position. The $5\sigma$ depth is about 29.1~mag in both filters, measured in $0.3''$-diameter apertures without aperture corrections. Because the host center is only $0.275''$ from the supernova, we refined the registration of each $12''$ cutout to suppress subtraction residuals, minimizing $\chi^2$ over the host pixels with the supernova masked \cite{Zhuang2026a}.

We measured fluxes in $11\times11$-pixel stamps with \texttt{jwst\_psfmc} v0.4.0 \cite{Zhuang2026a}, using a PSF built from isolated stars in the same epoch \cite{Zhuang2024} and normalized to an \texttt{STPSF} model \cite{Perrin2014}. To account for correlated noise in the resampled images, \texttt{jwst\_psfmc} evaluates the Gaussian likelihood in Fourier space using a noise power spectrum measured from blank sky \cite{Zhuang2026a} and samples the flux, centroid and a constant sky level with \texttt{emcee} \cite{ForemanMackey2013}, using uniform priors for the flux and the centroid (within $\pm0.03''$) and a Gaussian prior for the sky level measured from source-free stamps. For the F444W non-detections in Ep08 and Ep10, we restricted the centroid to within 0.1~pixel of the F200W position and adopted the 99.7th percentile of the flux posterior as the upper limit. Using Wide Ep01 alone as the reference changes the fluxes by less than $0.9\sigma$ in F200W and at most $0.2\sigma$ in F444W, with uncertainties larger by 4--9\% in F200W and 10--15\% in F444W.

Additional two-epoch JWST Target-of-Opportunity (ToO) follow-up observations of \afyl\ have been triggered under Cycle~5 program GO~12146 (comprising NIRCam F200W, F356W and F444W imaging and NIRSpec Fixed Slit PRISM/CLEAR spectroscopy in the first epoch, followed by a second epoch of NIRCam imaging 30--55~days later). These data will be incorporated into a future revision of this manuscript.

\subsection{NIRSpec spectroscopy and host light}

We observed \afyl\ with the NIRSpec micro-shutter assembly (MSA) in PRISM/CLEAR mode on 26~November 2026, 2.60~h after the Ep10 imaging, for 1,488~s in two nods (program GO~9263, observation~9, MSAID~36835). The host had been observed on 7~August with the same setup and exposure time (MSAID~10203). We reduced both observations with \texttt{jwst} v1.16.1 (\texttt{jwst\_1298.pmap}) and \texttt{msaexp} v0.9.20 \cite{Brammer2023}. The \Hb, \OIII, \Ha\ and \HeI\ lines of the host give $z=3.057\pm0.003$ (Extended Data Fig.~\ref{fig:ed_host_prism}), where the uncertainty combines the scatter among lines with the wavelength zero-point uncertainty from the source position within the shutter. For \afyl, we applied wavelength and path-loss corrections for its position in the shutter and extracted the spectrum with a point-source profile of zero intrinsic width, because the width fitted by \texttt{msaexp} stops near a soft lower limit for faint point sources, which makes the default profile too broad. The two exposures agree to 3\% in synthetic F200W flux.

In the Ep10 observation of \afyl\ (MSAID~36835), one of the two background shutters covers the southern companion, where we detect \OIII\ and \Ha\ at $z=3.06\pm0.01$ after accounting for the offset of the companion light from the shutter center (Extended Data Fig.~\ref{fig:ed_class}a, b). Because nod subtraction would imprint a spurious $3.5\sigma$ \OIII\ trough on the supernova spectrum, we instead subtracted a master background built per exposure from source-masked shutters across detector NRS1 (quadrants Q3 and Q4; 63 and 66 of 84 slitlets in the two exposures), scaled to the Q4 background level and normalized to the clean northern shutter, before optimal extraction. This reduced the \OIII\ residual to $0.9\sigma$ and raised the median signal-to-noise ratio per bin from 2.7 to 3.9.

To measure the host light in the supernova spectrum, we modeled the two-dimensional spectra of both exposures over the F200W band as a point source plus the light in the pre-explosion F200W image. Using Fourier optics calibrated to \texttt{msaexp} \cite{Brammer2023}, we followed this light through the telescope pupil, the open shutters and the spectrograph pupil, where part of the diffracted light is lost \cite{Jakobsen2022}. The pointing offset was small. Along the slit, the traces of \afyl\ and of six point sources in the same MSA pointing lie $6\pm3$ and $2\pm5$~mas, respectively, from the positions expected from NIRCam astrometry. Across the slit, the slit losses of the six sources, calibrated with 48 point sources across ten MSA visits in three Deep epochs, give an offset of $7\pm4$~mas. With these offsets and the noise of the image included in the fit, the host contributes $3.3\pm1.0$~nJy, or $3.4\pm1.0\%$ of the 96-nJy synthetic F200W flux before extinction correction, and other choices of the optical model and wavelength range give 2--5\%. After subtraction of the host contribution, the synthetic spectroscopic F200W flux ($93\pm3$~nJy, statistical) agrees with the single-exposure Ep10 F200W photometry ($93\pm5$~nJy), both before Galactic extinction correction. Uncertain slit losses still limit the absolute flux calibration of MSA spectra \cite{Boker2023,deGraaff2025}, but they depend little on wavelength from F150W to F356W. After we use the optical model to correct the 48 point sources to the extraction adopted for \afyl, their synthetic colors differ from NIRCam imaging by $+0.014\pm0.007$~mag in F150W$-$F200W (33 sources) and $+0.037\pm0.019$~mag in F356W$-$F200W (34 sources). In the distance fit we therefore left the normalization of the spectrum free and subtracted no host template. For template matching and display only, we scaled the spectrum by 0.964 to match the F200W photometry.

\subsection{Spectroscopic classification}

We classified the spectrum over rest-frame $3{,}500$--$8{,}000\,\text{\AA}$, which corresponds to $1.42$--$3.25\,\mu\mathrm{m}$ in the observed frame and covers 117 pixels. \texttt{SNID} v5.0 \cite{Blondin2007} cross-correlates the continuum-removed spectrum with a template library (v2.0). Among matches with a correlation score $r_{\rm lap}\geq5$ and a rest-frame redshift offset below 0.02 from the host, the leading 35 are all SNe~Ia, 31 of them normal, and the best is SN~1999ef at $+9.6$~d. Restricting the search to $+9$ to $+17$~d, which brackets the photometric phase, returns 95 matches, all of them SNe~Ia and 80 of them normal.

\texttt{NGSF} \cite{Howell2005,Goldwasser2022} fits the full spectrum, including its continuum, with a supernova template and an optional galaxy template. We used 30-\AA\ bins, 11 galaxy templates, $0\leq A_V\leq2$~mag and a minimum wavelength overlap of 70\%, and ranked the fits by $\chi^2/(N-k)^2$ for $N$ bins and $k$ template components, using \texttt{NGSF}'s internal Savitzky--Golay smoothing estimate of the flux uncertainty rather than the pipeline error spectrum. Restricting the phase to $+9$ to $+17$~d, SN~2011fe at $+11.4$~d ranks first with or without a host (reduced $\chi^2=0.91$ in both cases), whose fitted contribution of 4.3\% in F200W agrees with the estimate from the two-dimensional spectrum (Extended Data Fig.~\ref{fig:ed_class}c, d), and the leading three SN+host matches are all normal SNe~Ia (SN~2011fe, SN~2009ig and SN~2012ht). Within the same $+9$ to $+17$~d window, the second-ranked \texttt{SNID} match is the peculiar blue SN~2000cx at $+13.6$~d ($r_{\rm lap}=8.20$) \cite{Silverman2013}. However, \texttt{SALT3-NIR} fits the spectrum well ($\chi^2=122.2$ for 117 bins), and the spectrum lacks the strong high-velocity \CaII\ near-infrared absorption expected at $3.17$--$3.28\,\mu\mathrm{m}$ for SN~2000cx-like events. We measured the \SiII\ velocity from the minimum of a Gaussian fitted to the $\lambda6355$ trough, using the relativistic Doppler formula.

Core-collapse templates match poorly (Extended Data Table~\ref{tab:class}). Type~Ib templates after maximum light show prominent \HeI\ $\lambda\lambda5876,6678,7065$ absorption that \afyl\ lacks. Without a phase prior, the best Type~Ic match in \texttt{NGSF}, SN~2007gr, implies a phase of 6.4~d before maximum, but the supernova was already brighter in the imaging 14.7 rest-frame days earlier. We also used \texttt{sncosmo} \cite{Barbary2016} to fit the light curve and spectrum jointly with ten core-collapse templates. Five are from \texttt{SNANA}. The other five, from ref.~\citenum{Vincenzi2019}, do not cover F444W at this redshift and were fitted to F200W and the spectrum only. We varied the amplitude, the date of $B$-band maximum (between Ep08 and Ep10), host reddening ($E(B-V)\geq0$, $R_V=3.1$) and a gray scale for the spectrum. In all ten cases, the joint light-curve and spectral negative log-likelihood deviance ($-2\ln\mathcal{L}$, combining the photometric and spectral $\chi^2$ terms with the censored upper-limit likelihoods) exceeds that of the SN~Ia model (\texttt{SALT3-NIR} or \texttt{SALT3}) fitted to the same data by more than 400.

\subsection{Joint light-curve and spectral fit}

We fitted the photometry and spectrum jointly with \texttt{SALT3-NIR} \cite{Pierel2022} in \texttt{sncosmo} v2.13.2 \cite{Barbary2016}, using the 2025 NIRCam throughputs and fixing the redshift to that of the host. The model spectrum was convolved with the line-spread function of a centered point source from \texttt{MSAFIT} (resolving power $R=60$--215) \cite{deGraaff2024} and integrated over the 117 bins between rest-frame $3{,}510$ and $7{,}981\,\text{\AA}$ (excluding rest-frame wavelengths below $3{,}500\,\text{\AA}$, where SNe~Ia show greater ultraviolet diversity). A free gray factor, $s_{\rm spec}$, scales the model to the spectrum, so that the spectrum constrains only the shape of the spectral energy distribution and the photometry sets its flux. Because this factor averages over the full wavelength range of the fit, it can differ from the spectroscopic-to-imaging flux ratio in F200W alone.

We used Gaussian likelihoods, with measurement uncertainties only, for the spectrum and the four photometric detections. Each F444W non-detection contributes a censored term, $\ln\Phi[(F_{99.7}-F_{\rm model})/\sigma_{\rm eff}]$, where $F_{99.7}$ is the upper limit, $\Phi$ is the standard normal cumulative distribution and $\sigma_{\rm eff}=F_{99.7}/3$. We sampled the posterior with \texttt{emcee} \cite{ForemanMackey2013}. The priors were uniform in peak date, amplitude ($\log x_0$, with $M_B\geq-23.5$~mag), $x_1\in[-3,3]$, $c\in[-0.35,0.65]$ and $s_{\rm spec}\in[0.05,5]$.

The joint fit places $B$-band maximum at MJD~$61319.26^{+1.23}_{-1.16}$ and the spectrum at $+12.65^{+0.29}_{-0.30}$~d, with $s_{\rm spec}=0.912^{+0.039}_{-0.037}$ (Extended Data Fig.~\ref{fig:ed_salt_corner} and Extended Data Table~\ref{tab:fits}). It gives $\chi^2=122.2$ for the 117 spectral bins. The implied decline rate is $\Delta m_{15}(B)=1.04\pm0.06$~mag, and the rest-frame color at maximum is $B-V=-0.27\pm0.04$~mag (AB). In the photometry-only fit, about 10\% of the color posterior lies within 0.02~mag of the lower prior bound, so its median and width depend partly on the prior.

Changing the assumptions of the joint fit shifts the distance modulus by less than its statistical uncertainty. The shift is $-0.017$~mag for a correlation coefficient of 0.3 between neighboring spectral bins. Allowing a free fractional error floor on the model spectrum or replacing the F444W limits with the measured fluxes changes the distance modulus by 0.001~mag or less. Including the model covariance of \texttt{SALT3-NIR} in the photometric likelihood shifts the distance modulus by $+0.04$~mag and raises its statistical uncertainty to 0.08~mag. Our fiducial fit scales the model to the spectrum by a constant factor and therefore assumes that the shape of the spectrum is calibrated correctly. Comparisons of PRISM spectra with NIRCam photometry support this assumption over the wavelength range of our fit: in the JADES sample, the median ratio of the two fluxes varies by only about 0.01~dex (2\%) from F150W to F356W \cite{Scholtz2026}. To test the effect of a residual error, we replaced $s_{\rm spec}$ with a power law in observed wavelength, $s_0(\lambda/1.99\,\mu\mathrm{m})^\gamma$, for which $\gamma=0$ recovers a constant factor. The F150W$-$F200W and F356W$-$F200W offsets of our point sources correspond to $\gamma=+0.05\pm0.02$ and $-0.06\pm0.03$, respectively. A Gaussian prior of $\gamma=0\pm0.10$, which covers both, shifts the distance modulus by $-0.009$~mag, and a prior of $\gamma=-0.05\pm0.05$ shifts it by $-0.027$~mag (the tilt fit in Extended Data Table~\ref{tab:fits}). To test for residual host light, we subtracted host templates scaled to 5\% of the F200W flux, the upper end of the range measured from the two-dimensional spectra. This shifts the distance modulus by $+0.02$~mag for the \texttt{Prospector} host model and by $+0.05$~mag for the \texttt{NGSF} starburst template.

To test distance recovery from such sparse data, we simulated 2,048 data sets at the observed epochs from the posterior-median \texttt{SALT3-NIR} parameters, with the measured uncertainties and the two F444W limits, and fitted them with the same model and priors. The joint fit recovers the input distance modulus with a mean offset of $+0.006$~mag and an r.m.s. scatter of 0.07~mag, and its 68\% intervals contain the input in 68\% of cases. Redistributing the same total photometric signal-to-noise ratio across seven evenly spaced epochs changes the mean offset by only 0.002~mag, confirming that the three-epoch cadence introduces negligible bias. We therefore applied no correction for sparse sampling. These simulations do not test template mismatch, survey selection or spectral calibration.

\subsection{BayeSN cross-checks}

We repeated the fits with \texttt{BayeSN} v0.4.0, which models intrinsic color and dust separately \cite{Mandel2022,Ward2023}. We used the W22x version ($2{,}800$--$18{,}500\,\text{\AA}$) \cite{Pierel2024H0pe}, whose $u$-band training data and additional wavelength knot at $3{,}600\,\text{\AA}$ cover the blue end of our spectrum better than the original W22 model \cite{Ward2023}. Each fit used $R_V=2.53$, a uniform prior of $\pm10$ rest-frame days on the peak date and a free amplitude for the spectrum. All fits converged (Gelman--Rubin $\hat R\leq1.005$). We also ran them without Ep08, which precedes the first phase knot of the model at $-10$~d.

The public W22x template is calibrated to $H_0=73.24\,\mathrm{km\,s^{-1}\,Mpc^{-1}}$ \cite{Mandel2022,Ward2023,Pierel2024H0pe}, so we added $5\log(73.24/70)=0.098$~mag to its distance moduli. To verify that the two models share the same zero point after this shift, we simulated 150 low-redshift $BVRI$ light curves from the W22x population and fitted them with \texttt{SALT3-NIR}, finding a mean difference of only $+0.004\pm0.008$~mag relative to the input distances.

With photometry alone, \texttt{BayeSN} gives a distance modulus of $46.77\pm0.21$~mag, which is 0.30~mag below the \texttt{SALT3-NIR} value, because two bands provide little leverage to separate intrinsic color from dust. Adding the spectrum raises it to $46.99\pm0.20$~mag, within 0.05~mag of \texttt{SALT3-NIR} (Extended Data Fig.~\ref{fig:ed_bayesn} and Extended Data Table~\ref{tab:fits}). Excluding Ep08 changes either value by at most 0.02~mag.

The light-curve shapes agree less well. The joint \texttt{BayeSN} fit prefers a broader light curve (shape parameter $\theta=-1.49^{+0.43}_{-0.41}$, equivalent to $x_1\approx+1.2$) than \texttt{SALT3-NIR} ($x_1=+0.33$), and 22\% of its posterior draws lie beyond the broadest light curve in the training sample ($\theta=-1.81$). The agreement in distance therefore reflects a partial cancellation between the shape and color corrections. Because W22x was trained on broadband light curves only \cite{Foley2018,Avelino2019,Ward2023,Thorp2021}, we adopted \texttt{SALT3-NIR}, which was also trained on spectra, as our primary distance estimator and used \texttt{BayeSN} to gauge the dependence on the model.

\subsection{Distance calibration and uncertainties}

We computed \texttt{SALT3-NIR} distance moduli from the Tripp relation \cite{Tripp1998,Pierel2022,Pierel2024},
\begin{equation}\label{eq:tripp}
\mu_{\rm Tripp} = m_B - M_B^0 + \alpha x_1 - \beta c,
\end{equation}
where $m_B=10.607-2.5\log x_0$ is the rest-frame amplitude parameter (not an observed AB magnitude), $\alpha=0.148$ and $\beta=3.09$ \cite{Brout2022,Pierel2024}, and $M_B^0=-19.118$~mag for $H_0=70\,\mathrm{km\,s^{-1}\,Mpc^{-1}}$. The distance depends only on the combination $10.607-M_B^0=29.725$~mag, adopting the same zero-point convention as ref.~\citenum{Pierel2024} (whose published SN~2023adsy fit, $m_B=30.73$~mag for $x_0=7.12\times10^{-9}$ with $M_B^0=-19.36$~mag, implies the same constant to within 0.01~mag). Evaluating equation~(\ref{eq:tripp}) for each posterior draw preserves the parameter covariances and gives $\mu_{\rm Tripp}=47.036\pm0.071$~mag, where the uncertainties are statistical only.

The total uncertainty, $\sigma_{\mu,\rm tot}$, is the quadrature sum of the fit uncertainty, intrinsic scatter, weak lensing and the uncertainty in the host-mass correction. We adopted an intrinsic scatter of $\sigma_{\rm int}=0.094$~mag, the dispersion of \texttt{BayeSN} W22 for low-redshift SNe~Ia in the optical and near-infrared \cite{Ward2023}, although its applicability to \texttt{SALT3-NIR} at $z\simeq3$ is untested. For weak lensing we extrapolated the Dark Energy Survey relation $\sigma_{\rm lens}=0.052[D_M(z)/D_M(1)]^{3/2}$~mag \cite{Shah2024}, where $D_M$ is the transverse comoving distance, to obtain 0.139~mag. \afyl\ is not strongly lensed: the nearest foreground galaxy with a stellar mass above $10^9\,M_\odot$ lies $7.8''$ away, far outside its Einstein radius. The host-mass step measured at low redshift (about 0.054~mag) \cite{Brout2022} is uncalibrated at $z>2$, so we applied no correction and included half the step, $\sigma_{\rm host}=0.027$~mag, as an uncertainty \cite{Pierel2025}. The total is $\sigma_{\mu,\rm tot}=0.184$~mag, with lensing contributing 57\% of the variance. Applying the half step as a correction for a low-mass host \cite{Pierel2024} would lower the distance modulus by 0.027~mag. The \texttt{BayeSN} posteriors already include intrinsic scatter ($\sigma_0=0.097$~mag), so we added only the lensing and host-mass terms to them.

\afyl\ is unusually blue: retaining the first light curve for each distinct supernova identifier (CID) in the Pantheon+ release \cite{Scolnic2022,Brout2022}, we find that only 27 of 1,543 objects (1.7\%) have $c<-0.173$. For such blue, nearly dust-free supernovae, models that combine dust with intrinsic color variation find either that the linear relation still holds or that the slope is shallower, at about 2.0--2.5 \cite{Brout2021,Mandel2022}. Lowering $\beta$ from 3.09 to 2.3 while holding the correction fixed at the median Pantheon+ color ($c=-0.03$) would reduce the distance modulus by 0.11~mag and give a Hubble residual of $-0.12$~mag, which is still within the total uncertainty. The joint \texttt{BayeSN} fit, which separates intrinsic color from dust, gives a smaller shift ($-0.04$~mag) in the same direction.

We applied no correction for selection bias. At discovery \afyl\ was 2.25~mag brighter than the 50\% completeness limit in F200W. Injected sources of this brightness are recovered 98.4\% of the time, averaged over a range of host backgrounds \cite{Zhuang2026a}, and we expect nearly complete recovery against the faint background at its position. We selected \afyl\ for the November spectroscopy on the basis of its September brightness and its offset from the host nucleus, before fitting its peak luminosity or color. Because the full spectroscopic selection function is unknown, we quote only the imaging completeness.

\subsection{Hubble diagram and comparison samples}

The reference cosmology curves, \afyl\ and Pantheon+ distance moduli in Fig.~\ref{fig:hubble} are placed on the $H_0=70\,\mathrm{km\,s^{-1}\,Mpc^{-1}}$ scale. For the other JWST SNe~Ia, we show the published values reported on that scale without further shifts. For Pantheon+ \cite{Brout2022,Scolnic2022,Riess2022} we used the published \texttt{MU\_SH0ES} values, which include selection and host corrections, grouped light curves by CID and averaged repeated distance measurements with inverse-variance weights to obtain 1,543 distinct SNe~Ia, and added $5\log(73.04/70)=0.092$~mag. Among the Hubble Space Telescope (HST) events at $z>1.5$ \cite{Riess2018}, we mark separately the three that were classified photometrically, all at $z<1.9$, and the two at $z>1.9$, SN~Wilson ($z=1.91$) and SN~Colfax ($z=2.26$), following refs.~\citenum{Pierel2024,Pierel2025,Pierel2026}.

The plotted unlensed JWST SNe~Ia are $46.05^{+0.19}_{-0.18}$~mag for SN~2025ogs \cite{Siebert2026}, $46.10^{+0.17}_{-0.18}$~mag for SN~2023aeax \cite{Pierel2025} and $47.18^{+0.27}_{-0.28}$~mag for SN~2023adsy \cite{Pierel2024}. We omit strongly lensed JWST SNe~Ia that lack published standardized distances. The value for SN~2023adsy is from \texttt{SALT3-NIR} and includes corrections of $-0.027$~mag for host mass and $-0.018$~mag for selection bias, which we did not apply to \afyl. The flat $w$CDM curves use $(\Omega_{\rm m},w)=(0.309,-0.90)$ for Pantheon+ \cite{Brout2022} and $(0.264,-0.80)$ for DES-SN5YR \cite{DES2024}.

\subsection{Matter density from a single supernova}

We fitted $\Omega_{\rm m}$ to the joint \texttt{SALT3-NIR} distance of \afyl\ alone, assuming spatial flatness, a cosmological constant, negligible radiation and no evolution in standardized luminosity, with $H_0=70\,\mathrm{km\,s^{-1}\,Mpc^{-1}}$ and the calibration in equation~(\ref{eq:tripp}) held fixed. We used a Gaussian likelihood in distance modulus with a fixed width of $\sigma_{\mu,\rm tot}=0.184$~mag and placed no prior on $\Omega_{\rm m}$. The best fit is $\Omega_{\rm m}=0.319$, with a 68\% confidence interval of 0.238--0.420 ($\Delta\chi^2=1$). This result is conditional on the adopted calibration and light-curve model: shifting the distance modulus by $+0.10$ or $-0.10$~mag would move the best fit to 0.273 or 0.371, respectively.

\subsection{Host photometry and emission lines}

We measured the host and its southern companion in six pre-explosion NIRCam bands at 30~mas per pixel. Because light from the two galaxies overlaps, we modeled them together with \texttt{jwst\_psfmc} as PSF-convolved S\'ersic profiles, using the correlated-noise likelihood and including a faint neighbor $0.36''$ to the north and a constant sky level. We fitted the structural parameters in F200W and held them fixed in the other bands, leaving only the fluxes, sky level and a rigid shift free (Extended Data Table~\ref{tab:host_sed}).

We fitted the host emission lines with Gaussians on a linear continuum, convolved with a compact-source line-spread function \cite{deGraaff2024,Shajib2025}, and fixed the \OIII\ $\lambda4959/\lambda5007$ flux ratio to 1:2.98. For an intrinsic \Ha/\Hb\ ratio of 2.86 and the Calzetti attenuation law \cite{Calzetti2000}, the Balmer decrement gives $E(B-V)_{\rm gas}=0.33^{+0.27}_{-0.21}$~mag. To infer the gas-phase oxygen abundance, we combined the four direct-$T_e$-anchored strong-line calibrations ($R_3$, $R_{23}$, $O_{32}$ and Ne3O2) of ref.~\citenum{Sanders2024} (Extended Data Table~\ref{tab:host_sed}). For each Monte Carlo draw of the in-shutter line fluxes and Balmer-decrement reddening, we evaluated a joint $\chi^2$ across the four dust-corrected ratios using the published intrinsic calibration dispersions (0.09, 0.06, 0.29 and 0.24~dex, respectively, without modeling covariance between the calibrations) and sampled $12+\log(\mathrm{O/H})$ from the resulting likelihood, obtaining $8.01^{+0.12}_{-0.14}$ (0.21 of the solar value, 8.69). Although this value lies near the $R_3$ and $R_{23}$ turnovers (7.92 and 8.04), the observed ratios sit above both peaks so the likelihood is unimodal, and the monotonic $O_{32}$ and Ne3O2 indicators alone give $8.03^{+0.21}_{-0.22}$ (omitting $R_3$ or $R_{23}$ from the joint fit gives $8.02^{+0.14}_{-0.16}$ or $7.99^{+0.16}_{-0.18}$, respectively). At this metallicity we expect little contamination of \Ha\ by [N\,{\sc ii}].

To derive the star-formation rate, we scaled the spectrum to the host continuum measured in the images and applied the \Ha\ calibration of ref.~\citenum{Kennicutt2012}. The rate is $2.52^{+0.16}_{-0.15}\,M_\odot\,\mathrm{yr}^{-1}$ before and $7.0^{+8.8}_{-3.3}\,M_\odot\,\mathrm{yr}^{-1}$ after correction for dust. The corrected rate exceeds the 10-Myr average from the stellar population fits ($1.54\,M_\odot\,\mathrm{yr}^{-1}$) because the nebular attenuation ($A_V=1.35$~mag) is much higher than that of the stars (0.06~mag), and because the two measurements differ in timescale and calibration.

\subsection{Stellar populations and delay times}

The shutter used for the host spectrum excludes the southern companion. We therefore modeled the $0.7$--$5.2\,\mu\mathrm{m}$ spectrum jointly with the decomposed host photometry, using \texttt{Prospector} \cite{Johnson2021} with \textsc{fsps} v4.0 \cite{Conroy2009}, MIST v2.5 isochrones \cite{Choi2016}, a Kroupa initial mass function \cite{Kroupa2001}, \textsc{Cloudy} nebular emission \cite{Byler2017} and a two-component dust law \cite{Kriek2013}. We adopted a Gaussian redshift prior of $3.057\pm0.003$ and set the resolving power to 1.5 times the nominal slit value \cite{deGraaff2024,Shajib2025}. The fit includes a quadratic polynomial for the flux calibration of the spectrum and a 5\% error floor for the photometry. The gas-phase metallicity is tied to the stellar metallicity, and a free factor scales the uncertainties of the spectrum. We sampled the posterior with \texttt{nautilus} \cite{Lange2023}.

We compared four star-formation histories. Two are non-parametric, with seven bins in lookback time and a continuity prior on the ratio of the rates in adjacent bins that is either bursty (our fiducial model) or smooth \cite{Leja2019,Tacchella2022}. The other two are delayed-$\tau$ models with and without a recent burst. Across the four models, $\log(M_\star/M_\odot)$ ranges from 7.82 to 8.07, whereas the 10-Myr star-formation rate (1.49--1.54$\,M_\odot\,\mathrm{yr}^{-1}$), $A_V$ (0.05--0.06~mag) and stellar metallicity ($0.22\,Z_\odot$) hardly change (Extended Data Fig.~\ref{fig:ed_host_sed}). The fits favor the highest ionization parameter in the nebular grid ($\log U=-1$). Excluding posterior draws beyond this limit changes $\log M_\star$ by less than 0.03~dex.

To estimate the delay time of the progenitor, we multiplied each posterior draw of the star-formation history (SFR$[t]$) by a $t^{-1}$ delay-time distribution between 0.04 and 2.02~Gyr \cite{Maoz2014}, normalized each draw to a unit probability density over that interval and averaged the normalized densities across draws with equal weight. The median delay is 0.05--0.08~Gyr across the four models, and the probability of a delay below 0.5~Gyr is 89--100\% (94--100\% below 1.0~Gyr). Weighting the draws instead by their predicted total SN~Ia rate yields probabilities below 0.5~Gyr of 91--100\% across the four star-formation histories, raising the fiducial bursty-continuity value from 88.8\% to 98.5\%.

We fitted the six-band photometry of the southern companion with the same four models at fixed $z=3.057$. The fits give $\log(M_\star/M_\odot)=8.26$--8.77, mass-weighted ages of 0.18--0.78~Gyr and $A_V=0.30$--0.83~mag, so the companion holds 66--85\% of the stellar mass of the pair. Summing the physical star-formation histories of the host and companion ($\mathrm{SFR}_{\rm host}[t]+\mathrm{SFR}_{\rm comp}[t]$) before multiplying by $t^{-1}$ and normalizing to a unit probability density weights each galaxy by its expected SN~Ia rate, giving a probability of 79--93\% for a delay below 0.5~Gyr.

\subsection{Use of artificial intelligence}

Large language models (Claude, OpenAI Codex and Google Gemini) were used during the preparation of this work to assist with writing and debugging data-analysis and plotting scripts, checking internal numerical and citation consistency, and editing the manuscript for clarity and conciseness. No images or figures were created or altered with generative AI, and these tools were not used to generate or modify observational data, fabricate references or produce unverified scientific claims. All data reduction, modeling choices, numerical results, plotted figures, citations and scientific interpretations were independently verified and approved by the authors, who take full responsibility for the entire content of the manuscript.

\backmatter

\bmhead{Data availability}
NEXUS observations (programs 5105 and 9263) are available from \url{https://mast.stsci.edu}. We will deposit the reduced spectrum and photometry of \afyl\ on Zenodo upon publication. Pantheon+SH0ES distances are available at \url{https://github.com/PantheonPlusSH0ES/DataRelease}.

\bmhead{Code availability}
The correlated-noise PSF and galaxy-decomposition code (\texttt{jwst\_psfmc}) is available at \url{https://github.com/mingyangzhuang/jwst_psfmc}. We will archive the coaddition, registration and joint fitting scripts on GitHub and Zenodo upon publication.

\bmhead{Acknowledgements}
This work is based on observations made with the NASA/ESA/CSA James Webb Space Telescope (JWST), obtained from the Mikulski Archive for Space Telescopes (MAST) at the Space Telescope Science Institute, which is operated by the Association of Universities for Research in Astronomy, Inc., under NASA contract NAS~5-03127. These observations are associated with JWST Treasury programs GO~5105 and GO~9263 (NEXUS).

\bmhead{Author contributions}
M.-Y.Z. led the NEXUS transient search and analysis effort, designed the NIRSpec/MSA PRISM follow-up observations, reduced the NIRSpec spectra, performed the photometric, spectroscopic and cosmological analyses, led the scientific interpretation and wrote the manuscript. L.H. developed and ran the difference-imaging pipeline that discovered \afyl, and contributed to the initial analysis. Z.P. contributed to the NIRCam imaging reduction. J.D.R.P., M.E. and M.S. contributed to the Target-of-Opportunity (ToO) trigger (GO~12146). L.H., Y.S. and L.W. contributed to the scientific interpretation. M.-Y.Z. and Y.S. oversaw the project. All authors discussed the results and contributed to the refinement of the manuscript.

\bmhead{Competing interests}
The authors declare no competing interests.

\begin{appendices}
\renewcommand{\figurename}{Extended Data Fig.}
\renewcommand{\tablename}{Extended Data Table}
\renewcommand{\thefigure}{\arabic{figure}}
\renewcommand{\thetable}{\arabic{table}}
\setcounter{figure}{0}
\setcounter{table}{0}

\section*{Extended Data}

\begin{figure}[p]
\centering
\includegraphics[width=\textwidth]{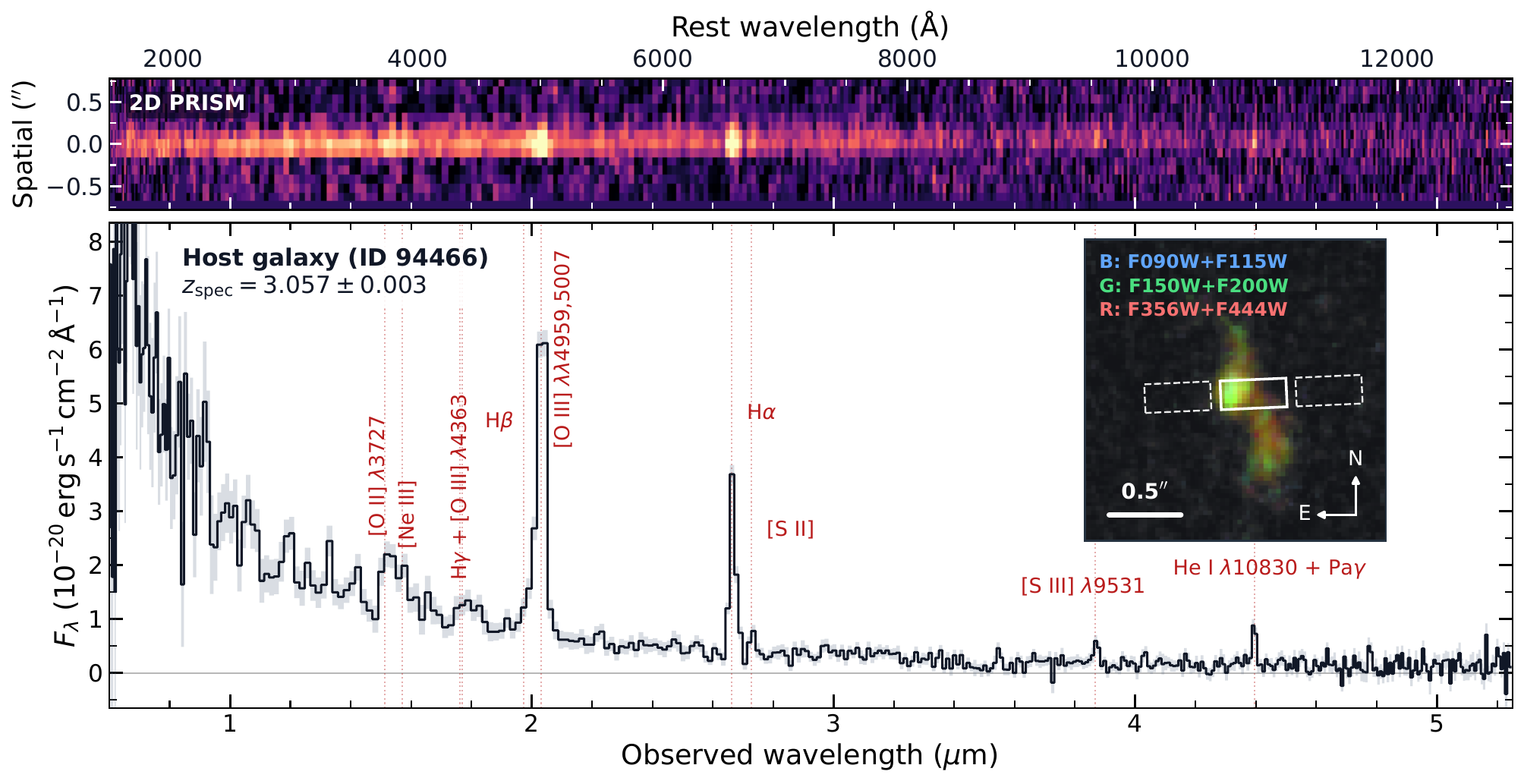}
\caption{\textbf{Spectrum of the host galaxy.} The top panel shows the rectified two-dimensional NIRSpec PRISM spectrum of the host (NEXUS DR1 ID~94466, MSAID~10203), taken on 7~August 2026. The bottom panel shows the extracted spectrum corrected for Galactic extinction (black, with $1\sigma$ uncertainties in gray). Red dotted lines mark the expected positions of nebular lines at $z=3.057$. The inset shows a pre-explosion NIRCam composite (F090W+F115W in blue, F150W+F200W in green, F356W+F444W in red) with the source shutter (solid white) and the nodded background shutters (dashed white). The scale bar is $0.5''$ long. North is up and east is left.}\label{fig:ed_host_prism}
\end{figure}

\begin{figure}[p]
\centering
\includegraphics[width=\textwidth]{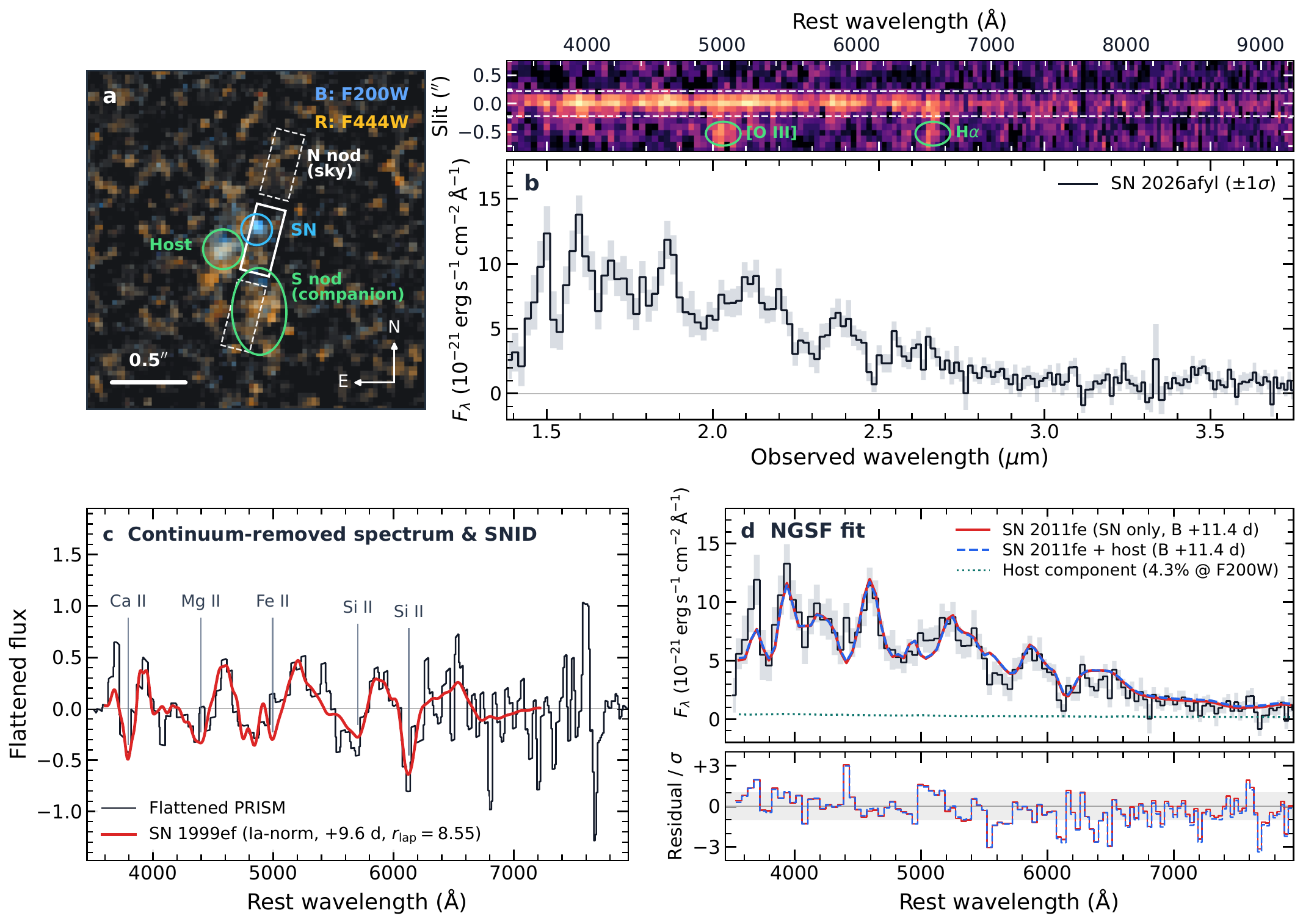}
\caption{\textbf{Shutter placement, spectrum and classification of \afyl.} \textbf{a}, NIRCam composite from 26~November 2026 (F200W in blue, F444W in red) with the source shutter (solid white) centered on \afyl\ (blue circle). The nodded background shutters (dashed white) cover clean sky to the north and the companion to the south. Green outlines mark the host, which lies outside the shutter opening, and the companion. The scale bar is $0.5''$ long. North is up and east is left. \textbf{b}, Two-dimensional PRISM spectrum (MSAID~36835) after master-background subtraction (top; north along the slit is up) and the extracted spectrum (bottom; black, with $1\sigma$ uncertainties in gray), corrected for Galactic extinction but not scaled to the photometry. Dashed lines mark the $\pm0.22''$ region that encloses more than 98\% of the point-source extraction weight. Green circles mark \OIII\ and \Ha\ emission from the companion at $z=3.06\pm0.01$. \textbf{c}, Continuum-removed spectrum (black) and the best \texttt{SNID} match, SN~1999ef, a normal SN~Ia at $+9.6$~d (red; $r_{\rm lap}=8.55$). \textbf{d}, Spectrum scaled to the F200W photometry and the best \texttt{NGSF} match, SN~2011fe at $+11.4$~d, fitted without a host (red) and with a starburst host (dashed blue). The host component (dotted teal) provides 4.3\% of the F200W flux. The lower panel shows residuals divided by the $1\sigma$ uncertainties, with the $\pm1\sigma$ range shaded.}\label{fig:ed_class}
\end{figure}

\begin{figure}[p]
\centering
\includegraphics[width=0.92\textwidth]{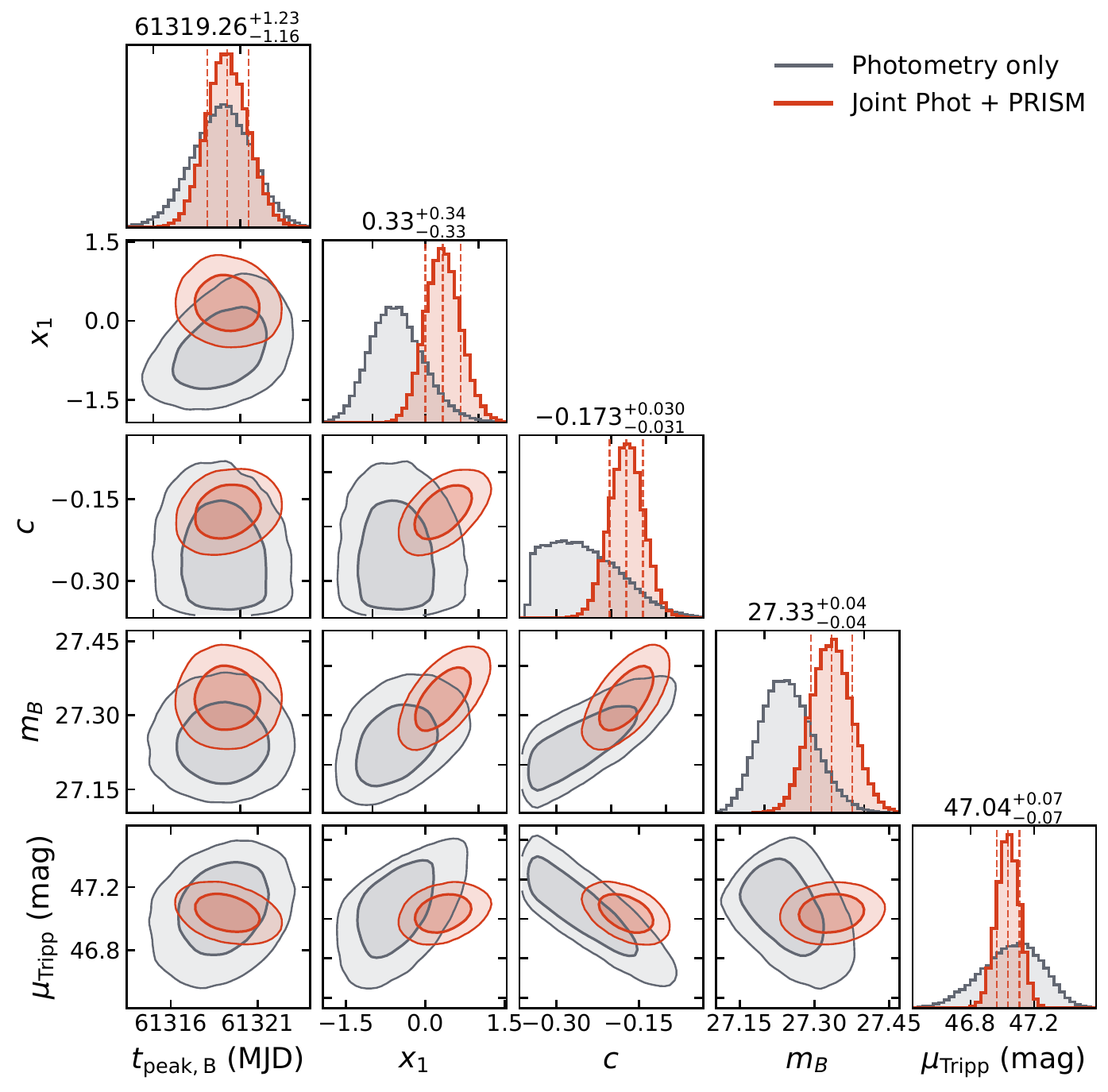}
\caption{\textbf{Posterior distributions of the \texttt{SALT3-NIR} fits.} The panels show one- and two-dimensional marginalized posteriors of the date of $B$-band maximum ($t_{\mathrm{peak},B}$, MJD), light-curve width ($x_1$), color ($c$), peak magnitude ($m_B$) and distance modulus ($\mu_{\rm Tripp}$) from the photometry alone (gray) and from the joint fit to the photometry and PRISM spectrum (red). Contours enclose 68\% and 95\% of the posterior probability. Dashed lines and the values above the diagonal panels give the 16th, 50th and 84th percentiles of the joint fit. The spread in $\mu_{\rm Tripp}$ is statistical only.}\label{fig:ed_salt_corner}
\end{figure}

\begin{figure}[p]
\centering
\includegraphics[width=\textwidth]{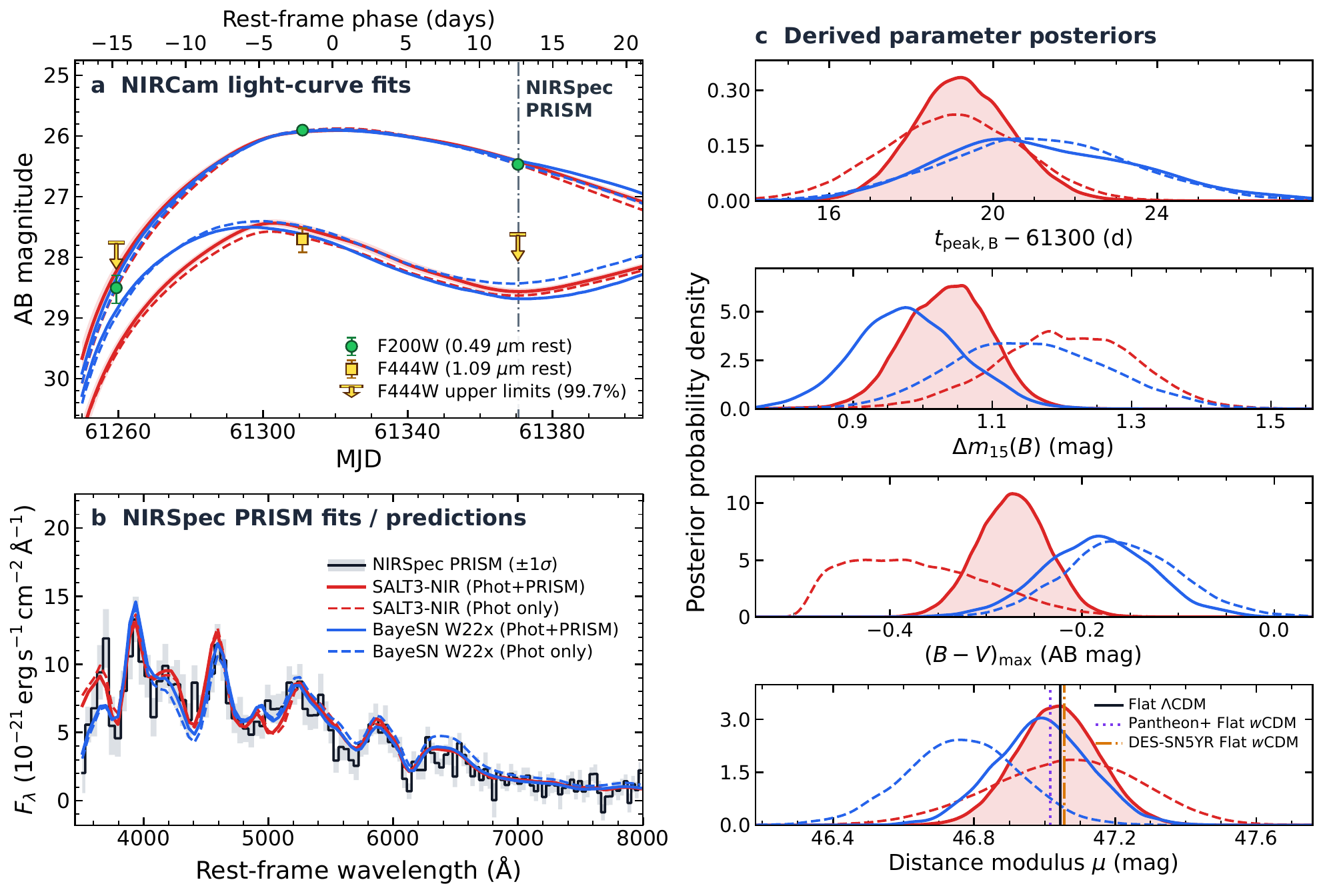}
\caption{\textbf{\texttt{SALT3-NIR} and \texttt{BayeSN} W22x fits with and without the spectrum.} The \texttt{SALT3-NIR} fits are shown in red and the \texttt{BayeSN} W22x fits in blue. Solid curves are joint fits to the photometry and PRISM spectrum, and dashed curves are fits to the photometry alone. \textbf{a}, F200W ($0.49\,\mu\mathrm{m}$ rest frame; green circles) and F444W ($1.09\,\mu\mathrm{m}$ rest frame; yellow square) photometry with $1\sigma$ error bars and 99.7th-percentile upper limits (arrows). Shading shows the 68\% interval of the joint \texttt{SALT3-NIR} fit. The vertical line marks the PRISM observation. \textbf{b}, PRISM spectrum scaled to the F200W photometry (black, with $1\sigma$ uncertainties in gray), compared with the joint fits and with the spectra predicted from the photometry alone. Models are convolved with the line-spread function. \textbf{c}, Posterior distributions of the date of $B$-band maximum, decline rate $\Delta m_{15}(B)$, rest-frame $B-V$ color at maximum (AB) and distance modulus. The fiducial fit is shaded. The distance posteriors include intrinsic scatter ($0.094$~mag for \texttt{SALT3-NIR} and $0.097$~mag for \texttt{BayeSN}) but not weak lensing or the host-mass uncertainty, and are therefore narrower than $\sigma_{\mu,\rm tot}$ in Extended Data Table~\ref{tab:fits}. Vertical lines show the distance moduli predicted by flat $\Lambda$CDM ($47.04$~mag, solid black) and by the flat $w$CDM fits to Pantheon+ ($47.02$~mag, dotted purple) and DES-SN5YR ($47.06$~mag, dash-dotted orange).}\label{fig:ed_bayesn}
\end{figure}

\begin{figure}[p]
\centering
\includegraphics[width=\textwidth]{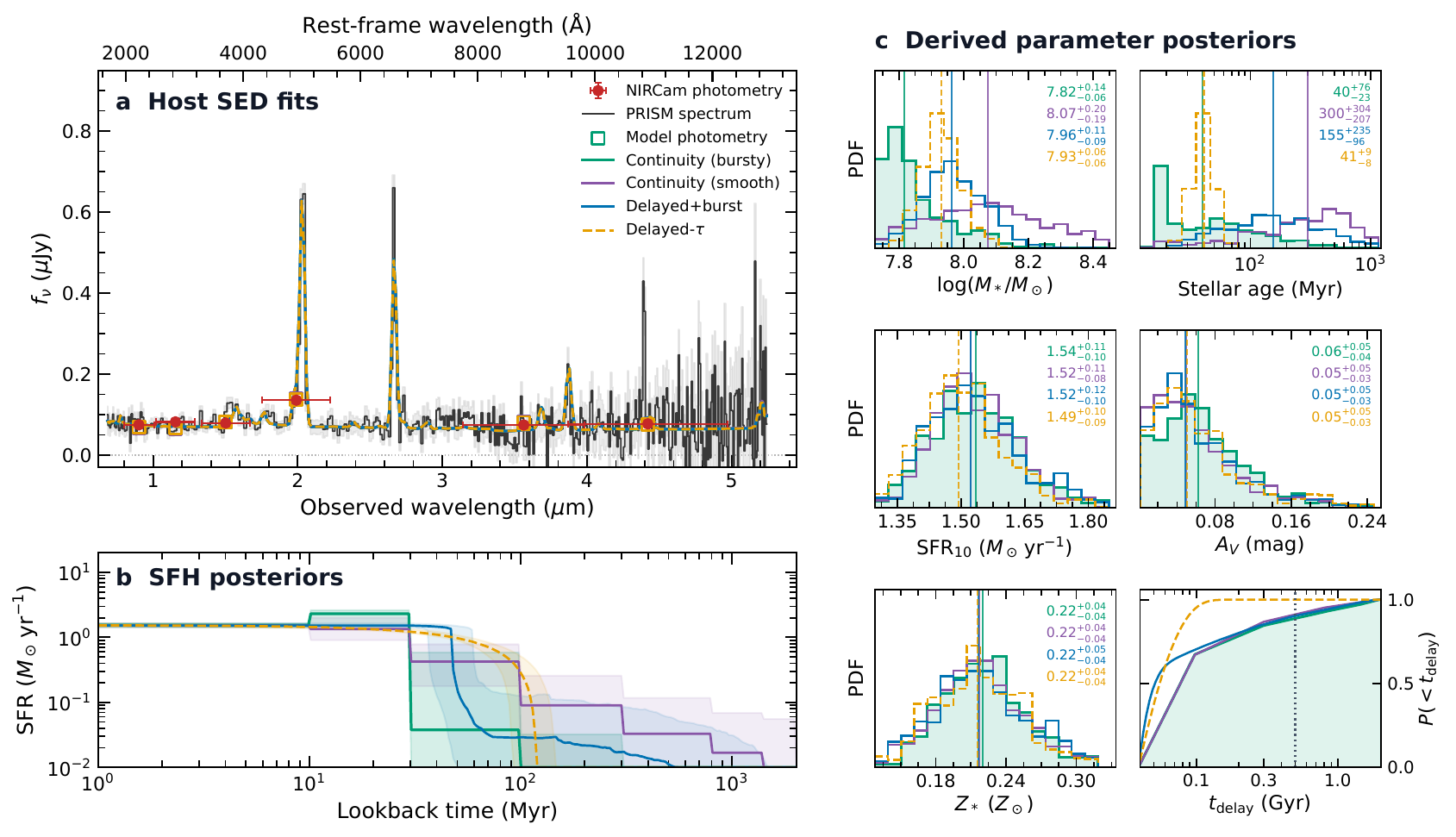}
\caption{\textbf{Stellar population models of the host.} Colors denote four star-formation histories: bursty continuity (fiducial, solid green), smooth continuity (solid purple), delayed-$\tau$ plus burst (solid blue) and delayed-$\tau$ (dashed orange). \textbf{a}, Pre-explosion NIRCam photometry of the host (red circles; horizontal bars show the filter widths) and the PRISM spectrum of 7~August 2026 scaled to the host continuum (black, with $1\sigma$ uncertainties in gray), compared with the posterior median model spectra and photometry (open squares). \textbf{b}, Star-formation rate as a function of lookback time (medians and 68\% intervals). \textbf{c}, Posterior distributions of stellar mass, mass-weighted stellar age, star-formation rate averaged over 10~Myr ($\mathrm{SFR}_{10}$), dust attenuation ($A_V$) and stellar metallicity ($Z_\star$). Vertical lines mark the medians, and the printed values give the medians and 68\% intervals. The final panel shows the cumulative probability of the progenitor delay time for a $t^{-1}$ distribution with a minimum delay of 40~Myr. The probabilities below 0.5~Gyr (dotted line) are 88.8\%, 91.2\%, 90.3\% and 100.0\% for the four models in the order listed above.}\label{fig:ed_host_sed}
\end{figure}

\begin{table}[htbp]
\caption{\textbf{JWST observations of \afyl\ in 2026.}}\label{tab:obs}
\footnotesize
\setlength{\tabcolsep}{2pt}
\begin{tabular*}{\textwidth}{@{\extracolsep{\fill}}lccccc@{}}
\toprule
UT date & MJD & Phase (d) & Filter & Flux (nJy) & AB mag \\
\midrule
\multicolumn{6}{c}{NIRCam photometry (Ref. image: GO~5105+9263; Sci. image: GO~9263)} \\
\midrule
Aug 07 & 61259.45 & $-14.74$ & F200W & $14.4 \pm 3.0$ & $28.50^{+0.26}_{-0.21}$ \\
Aug 07 & 61259.45 & $-14.74$ & F444W & $12.8^{+5.7}_{-5.6}$ & $> 27.75$ \\
Sep 27 & 61310.92 & $-2.05$ & F200W & $158.1^{+4.1}_{-4.2}$ & $25.90 \pm 0.03$ \\
Sep 27 & 61310.92 & $-2.05$ & F444W & $30.2 \pm 5.5$ & $27.70^{+0.22}_{-0.18}$ \\
Nov 26 & 61370.47 & $+12.62$ & F200W & $94.0 \pm 5.4$ & $26.47 \pm 0.06$ \\
Nov 26 & 61370.47 & $+12.62$ & F444W & $11.7^{+7.6}_{-7.5}$ & $> 27.62$ \\
\midrule
\multicolumn{6}{c}{NIRSpec PRISM/CLEAR spectroscopy (GO~9263)} \\
\midrule
Aug 07 & 61259.71 & \ldots & \multicolumn{3}{l}{Host (ID~94466; MSAID~10203)} \\
Nov 26 & 61370.57 & $+12.65$ & \multicolumn{3}{l}{SN (MSAID~36835)} \\
Nov 26 & 61370.57 & \ldots & \multicolumn{3}{l}{Companion (ID~94467; MSAID~36835 background shutter)} \\
\botrule
\end{tabular*}
\par\smallskip\noindent
MJDs are mean UTC midpoints of the exposures that cover the source. The midpoint of the 7~August host spectrum is estimated. The three imaging visits are NEXUS Deep Ep08, Ep09 and Ep10. Phases are rest-frame days from $B$-band maximum in the joint \texttt{SALT3-NIR} fit (MJD~61319.26) at $z=3.057$. Fluxes are measured relative to pre-explosion reference images and corrected for Galactic extinction, with $1\sigma$ uncertainties. F444W magnitudes for August and November are upper limits at the 99.7th percentile of the flux posterior (28.7 and 32.5~nJy), measured within 0.1~pixel of the F200W position.
\end{table}

\begin{table}[htbp]
\caption{\textbf{Light-curve and spectral fits of \afyl.}}\label{tab:fits}
\footnotesize
\setlength{\tabcolsep}{1.5pt}
\begin{tabular*}{\textwidth}{@{\extracolsep{\fill}}lcccccc@{}}
\toprule
Configuration & $t_{\mathrm{peak},B}$ & $x_1$ & $c$ & $m_B$ & $\mu_{\rm Tripp}$ & $\sigma_{\mu,\rm tot}$ \\
 & (MJD) & & & (mag) & (mag) & (mag) \\
\midrule
\multicolumn{7}{c}{SALT3-NIR} \\
\midrule
Phot + PRISM & $61319.26^{+1.23}_{-1.16}$ & $+0.33^{+0.34}_{-0.33}$ & $-0.173^{+0.030}_{-0.031}$ & $27.33 \pm 0.04$ & $47.04 \pm 0.07$ & $0.18$ \\
Phot only & $61319.00^{+1.68}_{-1.75}$ & $-0.56^{+0.54}_{-0.47}$ & $-0.256^{+0.077}_{-0.062}$ & $27.24^{+0.06}_{-0.05}$ & $47.07^{+0.18}_{-0.21}$ & $0.26$ \\
Phot + PRISM ($\rho = 0.3$) & $61319.44^{+1.30}_{-1.28}$ & $+0.08^{+0.37}_{-0.35}$ & $-0.185^{+0.035}_{-0.036}$ & $27.31 \pm 0.04$ & $47.02 \pm 0.08$ & $0.19$ \\
Phot + PRISM (free $f_{\rm sys}$) & $61319.28^{+1.22}_{-1.20}$ & $+0.32^{+0.34}_{-0.33}$ & $-0.173 \pm 0.031$ & $27.33 \pm 0.04$ & $47.04 \pm 0.07$ & $0.18$ \\
Phot + PRISM (tilt) & $61319.25^{+1.24}_{-1.21}$ & $+0.30^{+0.34}_{-0.32}$ & $-0.163 \pm 0.031$ & $27.34 \pm 0.04$ & $47.01 \pm 0.07$ & $0.19$ \\
\midrule
Configuration & $t_{\mathrm{peak},B}$ & $\theta$ & $A_V$ & $\mu_{\rm native}$ & $\mu_{H_0=70}$ & $\sigma_{\mu,\rm tot}$ \\
 & (MJD) & & (mag) & (mag) & (mag) & (mag) \\
\midrule
\multicolumn{7}{c}{BayeSN W22x} \\
\midrule
Phot + PRISM & $61320.93^{+2.77}_{-2.16}$ & $-1.49^{+0.43}_{-0.41}$ & $0.04^{+0.06}_{-0.03}$ & $46.89^{+0.13}_{-0.14}$ & $46.99^{+0.13}_{-0.14}$ & $0.20$ \\
Phot + PRISM (no Ep08) & $61316.24^{+2.56}_{-2.26}$ & $-1.82^{+0.43}_{-0.41}$ & $0.04^{+0.06}_{-0.03}$ & $46.91 \pm 0.13$ & $47.01 \pm 0.13$ & $0.20$ \\
Phot only & $61321.06^{+2.35}_{-2.28}$ & $-0.49^{+0.56}_{-0.57}$ & $0.06^{+0.09}_{-0.04}$ & $46.67 \pm 0.16$ & $46.77 \pm 0.16$ & $0.21$ \\
Phot only (no Ep08) & $61312.88^{+6.42}_{-7.94}$ & $-1.06^{+0.67}_{-0.68}$ & $0.10^{+0.15}_{-0.08}$ & $46.67^{+0.17}_{-0.20}$ & $46.77^{+0.17}_{-0.20}$ & $0.23$ \\
\botrule
\end{tabular*}
\par\smallskip\noindent
Values are posterior medians with 16th to 84th percentile intervals at fixed $z=3.057$. Phot denotes photometry, and no Ep08 denotes fits that exclude the 7~August epoch. Here $\rho$ is the correlation coefficient between neighboring spectral bins, $f_{\rm sys}$ is the fractional error floor on the model spectrum, and tilt denotes a power-law flux calibration with $\gamma=-0.05\pm0.05$. Uncertainties on $\mu_{\rm Tripp}$ are statistical, whereas those on the \texttt{BayeSN} distance moduli include intrinsic scatter ($\sigma_0=0.097$~mag). $\mu_{\rm native}$ is on the $H_0=73.24\,\mathrm{km\,s^{-1}\,Mpc^{-1}}$ scale and all other distance moduli are for $H_0=70\,\mathrm{km\,s^{-1}\,Mpc^{-1}}$. $\sigma_{\mu,\rm tot}$ includes intrinsic scatter, weak lensing and the host-mass uncertainty.
\end{table}

\begin{table}[htbp]
\caption{\textbf{Properties of the host galaxy and its companion.}}\label{tab:host_sed}
\footnotesize
\begin{tabular*}{\textwidth}{@{\extracolsep{\fill}}lcc@{}}
\toprule
Property & Host (ID~94466) & Companion (ID~94467) \\
\midrule
\multicolumn{3}{c}{NIRCam photometry and F200W morphology ($\sim5{,}000\,$\AA\ rest)} \\
\midrule
F090W flux (nJy) & $74.7 \pm 7.5$ & $40.8 \pm 15.6$ \\
F115W flux (nJy) & $82.1 \pm 6.7$ & $59.0 \pm 14.4$ \\
F150W flux (nJy) & $79.1 \pm 6.4$ & $45.2 \pm 13.9$ \\
F200W flux (nJy) & $135.6 \pm 3.5$ & $116.9 \pm 6.4$ \\
F356W flux (nJy) & $74.4 \pm 3.9$ & $91.2 \pm 6.8$ \\
F444W flux (nJy) & $77.1 \pm 3.1$ & $94.1 \pm 5.0$ \\
Effective radius, $R_e$, arcsec (kpc) & $0.073 \pm 0.002$ ($0.55 \pm 0.01$) & $0.231 \pm 0.014$ ($1.74 \pm 0.11$) \\
S\'ersic index, $n$ & $0.58 \pm 0.07$ & $0.47^{+0.09}_{-0.08}$ \\
\midrule
\multicolumn{3}{c}{NIRSpec PRISM nebular properties} \\
\midrule
Spectroscopic redshift, $z_{\rm spec}$ & $3.057 \pm 0.003$ & $3.06 \pm 0.01$ \\
{[O\,{\sc ii}]} $\lambda\lambda3727,3729$ flux ($10^{-18}\,\mathrm{erg\,s^{-1}\,cm^{-2}}$) & $4.74^{+1.18}_{-1.12}$ & \ldots \\
{[Ne\,{\sc iii}]} $\lambda3869$ flux ($10^{-18}\,\mathrm{erg\,s^{-1}\,cm^{-2}}$) & $3.59^{+1.04}_{-0.96}$ & \ldots \\
\Hb\ flux ($10^{-18}\,\mathrm{erg\,s^{-1}\,cm^{-2}}$) & $1.99 \pm 0.54$ & \ldots \\
\OIII~$\lambda5007$ flux ($10^{-18}\,\mathrm{erg\,s^{-1}\,cm^{-2}}$) & $17.75^{+0.67}_{-0.66}$ & \ldots \\
\Ha\ flux ($10^{-18}\,\mathrm{erg\,s^{-1}\,cm^{-2}}$) & $8.38^{+0.43}_{-0.42}$ & \ldots \\
$\mathrm{EW}_0(\text{\OIII}+\text{\Hb})$ (\AA) & $868^{+97}_{-83}$ & \ldots \\
$\mathrm{EW}_0(\text{\Ha})$ (\AA) & $590^{+65}_{-56}$ & \ldots \\
$E(B-V)_{\rm gas}$ (mag) & $0.33^{+0.27}_{-0.21}$ & \ldots \\
$12 + \log(\mathrm{O/H})$ & $8.01^{+0.12}_{-0.14}$ & \ldots \\
$\mathrm{SFR}(\text{\Ha})$ ($M_\odot\,\mathrm{yr}^{-1}$) & $7.0^{+8.8}_{-3.3}$ & \ldots \\
\midrule
\multicolumn{3}{c}{Prospector stellar population parameters} \\
\midrule
$\log(M_\star/M_\odot)$ & $7.82^{+0.14}_{-0.06}$ & $8.53^{+0.32}_{-0.47}$ \\
$\mathrm{SFR}_{10}$ (10~Myr average, $M_\odot\,\mathrm{yr}^{-1}$) & $1.54^{+0.11}_{-0.10}$ & $1.89^{+4.35}_{-1.50}$ \\
$\mathrm{SFR}_{100}$ (100~Myr average, $M_\odot\,\mathrm{yr}^{-1}$) & $0.69^{+0.20}_{-0.07}$ & $1.14^{+1.32}_{-0.70}$ \\
Mass-weighted age, $t_M$ (Gyr) & $0.040^{+0.076}_{-0.023}$ & $0.214^{+0.435}_{-0.187}$ \\
Dust attenuation, $A_V$ (mag) & $0.06^{+0.05}_{-0.04}$ & $0.56^{+0.68}_{-0.41}$ \\
Stellar metallicity, $Z_\star/Z_\odot$ & $0.22 \pm 0.04$ & $0.07^{+0.21}_{-0.05}$ \\
Inferred delay time ($t^{-1}$ DTD, Gyr) & $0.08^{+0.21}_{-0.03}$ & \ldots \\
$P(t_{\rm delay} < 0.5\,\mathrm{Gyr})$ (\%) & $88.8$ & \ldots \\
\botrule
\end{tabular*}
\par\smallskip\noindent
Values are posterior medians with 16th to 84th percentile intervals. NIRCam flux uncertainties are statistical. The stellar population fits also include a 5\% calibration floor. Emission-line fluxes are Milky Way-dereddened in-shutter measurements used for the nebular reddening and metallicity ratios. $\mathrm{SFR}(\text{\Ha})$ scales the \Ha\ flux by 0.712 to the decomposed host continuum and corrects for dust. Stellar population parameters are for the fiducial bursty continuity model (see Methods and Extended Data Fig.~\ref{fig:ed_host_sed} for the other star-formation histories). DTD stands for delay-time distribution.
\end{table}

\begin{table}[htbp]
\caption{\textbf{Comparison of \afyl\ with supernova templates.}}\label{tab:class}
\scriptsize
\setlength{\tabcolsep}{1.5pt}
\begin{tabular*}{\textwidth}{@{\extracolsep{\fill}}llcccc@{}}
\toprule
\multicolumn{6}{c}{SNID cross-correlation ($z=3.057$, $3{,}500$--$8{,}000\,\text{\AA}$)} \\
\midrule
Template & Subtype & Rank & Phase (d) & $r_{\rm lap}$ & $+9$--$17$~d $r_{\rm lap}$ \\
\midrule
SN~1999ef & Ia-norm & 1 & $+9.6$ & $8.55$ & $8.55$ \\
SN~2008D & Ib-pec & 36 & $-9.3$ & $6.12$ & outside phase range \\
SN~2000H & IIb & 45 & $+6.7$ & $5.99$ & outside phase range \\
SN~1994I & Ic & 57 & $-5.4$ & $5.64$ & outside phase range \\
\midrule
\multicolumn{6}{c}{NGSF full-flux matching ($z=3.057$, F200W-scaled)} \\
\midrule
Template & Subtype & Phase (d) & SN-only & SN+host & Note \\
\midrule
SN~2011fe & Ia-norm & $+11.4$ & 1 ($0.91$) & 1 ($0.91$) & $4.3\%$ F200W host \\
SN~2007gr & Ic & $-6.4$ & 3 ($1.11$) & 9 ($2.02$) & $A_V=0.6$~mag (SN+host) \\
\midrule
\multicolumn{6}{c}{sncosmo joint spectrophotometric fits ($z=3.057$)} \\
\midrule
Template & Subtype & Data set & $\chi^2_{\rm phot}$ & $\chi^2_{\rm spec}$ & $-2\ln\mathcal{L}$ \\
\midrule
\texttt{SALT3-NIR} & Ia & All+PRISM & $4.4$ & $122.2$ & $126.6$ \\
\texttt{snana-2006kv} & IIP & All+PRISM & $128.4$ & $512.2$ & $640.6$ \\
\texttt{snana-2004fe} & Ic & All+PRISM & $80.2$ & $1{,}096.9$ & $1{,}177.0$ \\
\texttt{snana-2004gv} & Ib & All+PRISM & $260.4$ & $1{,}133.4$ & $1{,}393.8$ \\
\texttt{SALT3} & Ia & F200W+PRISM & $1.9$ & $120.7$ & $122.6$ \\
\texttt{v19-2004et-corr} & II & F200W+PRISM & $101.8$ & $427.5$ & $529.3$ \\
\texttt{v19-2009jf-corr} & Ib & F200W+PRISM & $86.9$ & $706.8$ & $793.7$ \\
\texttt{v19-2007gr-corr} & Ic & F200W+PRISM & $9.1$ & $1{,}057.9$ & $1{,}067.0$ \\
\texttt{v19-2008ax-corr} & IIb & F200W+PRISM & $48.5$ & $1{,}043.2$ & $1{,}091.7$ \\
\botrule
\end{tabular*}
\par\smallskip\noindent
\texttt{SNID} rows give the best match of each listed type and its rank. The last column gives the score for the same template in the $+9$ to $+17$~d search. \texttt{NGSF} columns give the rank, with the reduced $\chi^2$ in parentheses, for fits without and with a host component, ranked by $\chi^2/(N-k)^2$ using \texttt{NGSF}'s internal Savitzky--Golay smoothing estimate of the flux uncertainty rather than the pipeline error spectrum. Restricting the phase to $+9$ to $+17$~d leaves SN~2011fe at rank~1 (unchanged reduced $\chi^2$), places SN~2009ig at rank~2, and yields no core-collapse template among the best 10 SN-only matches or the 7 returned SN+host matches. The SN~2007gr row is from the unrestricted search (without a host, no Type~Ib or Type~II template is among the best 15 matches; with a host, none is among the best 11). The \texttt{sncosmo} rows show representative core-collapse templates from the ten that were fitted. Those labeled \texttt{v19} are from ref.~\citenum{Vincenzi2019}. All+PRISM denotes the F200W, F444W and PRISM data. $\chi^2_{\rm phot}$ includes the contribution of the F444W upper limits, $\chi^2_{\rm spec}$ is for 117 bins ($3{,}510$--$7{,}981\,\text{\AA}$ rest frame) and $-2\ln\mathcal{L}$ omits a constant common to all models.
\end{table}

\end{appendices}

\clearpage
\bibliography{sn-bibliography}

\end{document}